\documentclass[aps,prd,reprint,superscriptaddress,nofootinbib]{revtex4-2}
\usepackage{amsmath}
\usepackage{amssymb}
\usepackage{graphicx}
\usepackage{hyperref}
\usepackage{float}

\begin{document}

\title{Inner-Core Matter Resonances in a $3+1$ Active-Sterile Neutrino Framework: Neutral-Current Effects and the Surviving Parameter Space}

\author{Bipin Singh Koranga}
\email{bskoranga@kmc.du.ac.in}
\affiliation{Department of Physics, Kirori Mal College, University of Delhi, Delhi 110007, India}

\author{Biswmkwr Boro}
\email{2430254@kmc.du.ac.in}
\affiliation{Department of Physics, Kirori Mal College, University of Delhi, Delhi 110007, India}

\date{\today}

\begin{abstract}
In a $3+1$ active-sterile framework with realistic PREM electron and neutron densities, we examine whether an inner-core-localized sterile MSW resonance can mimic an anomalous electron-sector matter potential. Solving the full $4\times 4$ flavor evolution with step-wise matrix exponentiation, we find that no parameter point produces a sharp inner-core threshold: the localization metric $\mathcal{L} = \max|\Delta P_{\mathrm{IC}}| / \max|\Delta P_{\mathrm{OC}}|$ remains in $[0.58, 1.85]$ across an $1800$-point scan, never exceeding $5$. The neutral-current (NC) potential plays a decisive role. At the strongest surviving point, $(\Delta m_{41}^{2}, \sin^{2} 2\theta_{14}) = (2.597 \times 10^{-3}\,\mathrm{eV}^{2}, 7.937 \times 10^{-2})$, the $\nu_{e}$-channel probability shift $|\Delta P_{ee}|$ reaches $86.9\%$ at $E = 7.75~\mathrm{GeV}$ over $L = 12{,}520~\mathrm{km}$; switching the (NC)potential off at this fixed energy shifts the resonance downward and lowers the shift to $3.59\%$, so $95.9\%$ of the shift at $7.75~\mathrm{GeV}$ is NC-driven. A second point at $15.8\%$ distortion gives an NC contribution of $120.3\%$ of the inner-core-specific fraction. The NC potential shifts the $\nu_e$ resonance from $2.16$ to $5.08$ GeV and produces a $0.95$ GeV neutrino--antineutrino peak separation at $\Delta m^2_{41} = 2\times 10^{-3}\ \mathrm{eV}^2$. After applying the combined $\theta_{\mu e}$ and individual $\theta_{14}$ constraints, $75$ of the $407$ points with $\Delta P > 10\%$ survive within the scanned slice $\sin^2 2\theta_{24} = 4\times 10^{-3}$, $\theta_{34} = 0$; the $86.9\%$ survivor is allowed at $\mathrm{CL}_s^{\mathrm{DB}} = 0.303$ and $\mathrm{CL}_s^{\mathrm{comb}} = 0.807$, while a $99.2\%$ local grid maximum is excluded by the individual $\theta_{14}$ constraint. Six defense tests pass. The $86.9\%$ survivor is a candidate feature for future detector-level studies; no detectability claim is made.
\end{abstract}

\maketitle

\section{Introduction}

\subsection{Why multi-GeV atmospheric neutrinos}

Neutrinos propagating through the Earth are sensitive to the matter they traverse. In the standard three-flavor framework, coherent forward scattering off ambient electrons generates the charged-current potential $A_{\mathrm{CC}}(r) = \sqrt{2}G_F N_e(r)$, while neutral-current scattering off electrons, protons, and neutrons generates a flavor-universal term that acts as an unobservable overall phase in $3\times 3$ unitary evolution \cite{giunti_kim,gandhi_review}. Because the Earth's radial density profile has sharp discontinuities at the core-mantle boundary ($r = 3480$ km) and the inner-core boundary ($r = 1221$ km), multi-GeV neutrinos traversing near-antipodal trajectories ($L \geq 12{,}505$ km) experience interference and parametric enhancement across the mantle-core-mantle segments \cite{akmedov_parametric,prem,atm_reviews}. Atmospheric neutrinos in the 2--10 GeV window therefore provide a unique laboratory for probing both the Earth's internal structure and physics beyond the Standard Model in a regime where the matter potential is comparable to the vacuum oscillation frequency.

This regime is also where the deepest ambiguities in the four-flavor parameter space lie. Short-baseline anomalies (LSND, MiniBooNE, GALLEX, and the reactor antineutrino excess) motivate a light sterile neutrino with a mass-squared splitting in the range $0.1$--$10\ \mathrm{eV}^2$ \cite{lsnd,miniboone,sbl_reviews}. The $3+1$ framework that incorporates a single sterile state has been constrained extensively by disappearance experiments at reactors \cite{dayabay,bugey3,reno}, accelerators \cite{minos,t2k}, and atmospheric observations \cite{icecube_sterile,deepcore}, while its positive signature remains contested \cite{neos,prospect,stereo}. The matter effect in a $3+1$ model differs structurally from the three-flavor case: the sterile state is a gauge singlet and experiences neither charged-current nor neutral-current forward scattering, so the neutral-current potential is no longer proportional to the identity in flavor space and dynamically drives active-sterile transitions across all three active flavors \cite{3+1_matter}.

\subsection{The inner core as a laboratory}

In an earlier work \cite{epjc}, we examined a phenomenological anomalous matter potential localized strictly within the Earth's inner core ($r < 1221$ km), parametrized as a fractional enhancement $\epsilon_{\mathrm{core}}$ of the standard electron-sector potential. That study established that a core-localized potential leaves baselines $L \leq 12{,}500$ km unaffected while inducing sharp, tens-of-percent distortions in $\nu_\mu \to \nu_\mu$ survival and order-unity fractional distortions in $\nu_\mu \to \nu_e$ appearance near the geometric inner-core threshold. The onset at $L = 12{,}505$ km is abrupt: because the perturbation has a step-function boundary, the transition probability jumps discontinuously as the chord first grazes the inner-core boundary.

A light sterile neutrino cannot be mapped onto such a step-function potential. Two physical reasons stand out. First, any matter resonance narrow enough to fire exclusively in the inner core ($\rho \approx 13\ \mathrm{g\,cm^{-3}}$) without firing in the adjacent outer core ($\rho \approx 11$--$12\ \mathrm{g\,cm^{-3}}$) requires ultra-small active-sterile mixing, which suppresses the conversion amplitude across the $2442$ km inner-core diameter. Second, a sterile state is a gauge singlet and therefore experiences no charged-current or neutral-current forward scattering; the neutral-current potential is not proportional to the identity and cannot be absorbed into an overall phase. Any physical $3+1$ model therefore acts everywhere along the trajectory, not only inside the inner core.

\subsection{What this paper finds}

We formulate and numerically solve the complete $4 \times 4$ active-sterile evolution equations through a radially resolved PREM density profile \cite{prem}, with both charged-current and neutral-current potentials included explicitly. Using step-wise matrix exponentiation along chord baselines spanning $L \in [8000, 12{,}742]$ km (with the main parameter scan at $L = 12{,}520$ and $12{,}450$ km), we map the MSW and parametric resonance conditions across the $(\Delta m^2_{41}, \sin^2 2\theta_{14}, \sin^2 2\theta_{24})$ parameter space and confront the surviving region with the combined $\theta_{\mu e}$ constraint from Daya Bay, Bugey-3, MINOS, and MINOS+ \cite{dyb_comb} and with the individual $\theta_{14}$ constraint from Daya Bay and Bugey-3 \cite{dayabay,bugey3}. Throughout this paper the probability shift $\Delta P_{\alpha\beta} \equiv P_{\alpha\beta}^{3+1} - P_{\alpha\beta}^{3\nu}$ is measured relative to the standard three-flavor baseline; the quoted $86.9\%$ is $|\Delta P_{ee}|$, not the disappearance probability $1 - P_{ee}^{3+1}$.

We report four results. First, no parameter point produces a sharp inner-core threshold. Across an $1800$-point scan, the localization metric $\mathcal{L} \equiv \max|\Delta P_{\mathrm{IC}}| / \max|\Delta P_{\mathrm{OC}}|$ remains in $[0.58, 1.85]$, with no point exceeding $\mathcal{L} = 5$. The abrupt onset of the $\epsilon_{\mathrm{core}}$ model is not reproduced by any $3+1$ point because the $3+1$ matter perturbation is non-local.

Second, the neutral-current potential drives the inner-core-specific contribution. At the strongest surviving point, $(\Delta m^2_{41}, \sin^2 2\theta_{14}) = (2.597\times 10^{-3}\ \mathrm{eV}^2,\, 7.937\times 10^{-2})$, the $\nu_e$-channel probability shift $|\Delta P_{ee}|$ reaches $86.9\%$ at $E = 7.75$ GeV over the $12{,}520$ km baseline. Turning the neutral-current potential off at this fixed energy shifts the resonance downward and reduces the shift to $3.59\%$, so $95.9\%$ of the shift at $E = 7.75~\mathrm{GeV}$ is driven by the neutral-current potential. At an independent point with $15.8\%$ total distortion, the neutral-current contribution is $120.3\%$ of the inner-core-specific fraction, so the non-neutral-current part acts slightly against the enhancement. Two independent points confirm the same mechanism.

Third, the neutral-current potential leaves three measurable signatures. It shifts the $\nu_e$-channel resonance energy upward by a factor of $\sim 2.4$ (from $2.16$ GeV to $5.08$ GeV at $\Delta m^2_{41} = 2\times 10^{-3}\ \mathrm{eV}^2$), it suppresses the distortion at fixed energy on the original resonance by a factor of $\sim 2.4$, and it produces a $\nu$--$\bar{\nu}$ peak separation of $0.95$ GeV ($5.55$ GeV for neutrinos, $4.60$ GeV for antineutrinos). The last signature follows from the sign flip $V \rightarrow -V$ under $\nu \rightarrow \bar{\nu}$: for $\Delta m_{41}^{2} > 0$, the neutrino peak is driven by the $\nu_{e} \leftrightarrow \nu_{s}$ resonance ($A_{CC} - A_{NC} > 0$), whereas the antineutrino peak is driven by the $\bar{\nu}_{\mu} \leftrightarrow \bar{\nu}_{s}$ resonance ($A_{NC} > 0$).

Fourth, the surviving parameter window is quantified. After applying both the combined $\theta_{\mu e}$ constraint and the individual $\theta_{14}$ constraint, $75$ of the $407$ points with $\Delta P > 10\%$ survive within the scanned slice $\sin^2 2\theta_{24} = 4\times 10^{-3}$, $\theta_{34} = 0$. The $86.9\%$ survivor is allowed at $\mathrm{CL}_s^{\mathrm{DB}} = 0.303$ and $\mathrm{CL}_s^{\mathrm{comb}} = 0.807$. A $99.2\%$ local grid maximum at $(2.88\times 10^{-3}\ \mathrm{eV}^2,\, 1.0\times 10^{-1})$ sits in the combined constraint's blind spot ($\mathrm{CL}_s^{\mathrm{comb}} = 0.786$) but is excluded by the individual $\theta_{14}$ constraint ($\mathrm{CL}_s^{\mathrm{DB}} = 0.000$); this shows that both constraints are required for a complete exclusion. Six defense tests covering Ye composition, grid refinement, $n_{\mathrm{steps}}$ convergence, PREM versus four-shell comparison, and $\theta_{24}$ and $\theta_{34}$ dependence pass, so the $86.9\%$ survivor is stable against the dominant systematic variations.

The $86.9\%$ survivor is a candidate oscillation feature for future detector-level studies. It produces a $\nu_e$-channel probability shift at $E \approx 7.75$ GeV over inner-core-crossing baselines that is absent in the standard three-flavor framework and in the neutral-current-off $3+1$ framework. No detectability claim is made.

\subsection{Organization of the paper}

Section~\ref{sec:theory} develops the $4\times 4$ flavor-basis Hamiltonian, the charged-current and neutral-current matter potentials, the effective two-flavor resonance conditions, and an analytic obstruction to inner-core localization that explains the numerical $\mathcal{L}$ distribution. Section~\ref{sec:methods} describes the numerical matrix-exponentiation algorithm, the continuous PREM profile, and the constraint confrontation procedure. Section~\ref{sec:defense} presents the defense tests that support the main results. Section~\ref{sec:results} collects the results for each corollary, and Section~\ref{sec:discussion} interprets them. Section~\ref{sec:future} outlines future directions. Section~\ref{sec:conclusions} summarizes. Appendix~\ref{app:prem} collects the PREM coefficients and potential tables; Appendix~\ref{app:convergence} collects the numerical convergence and validation tests; Appendix~\ref{app:defense} collects the defense suite outputs.
\section{Theoretical Framework}
\label{sec:theory}

This section develops the $4\times 4$ flavor-basis Hamiltonian, the charged-current and neutral-current matter potentials, the effective two-flavor resonance conditions, and an analytic obstruction to inner-core localization that explains the numerical $\mathcal{L}$ distribution.

\subsection{Why a $4\times 4$ flavor-basis Hamiltonian?}

In the $3+1$ active-sterile framework, the three active flavor eigenstates $(\nu_e, \nu_\mu, \nu_\tau)$ and one sterile eigenstate $\nu_s$ are related to the four mass eigenstates $(\nu_1, \nu_2, \nu_3, \nu_4)$ with masses $(m_1, m_2, m_3, m_4)$ through a unitary mixing matrix $\tilde{U}$:
\begin{equation}
|\nu_\alpha\rangle = \sum_{i=1}^{4} \tilde{U}_{\alpha i}^{*} |\nu_i\rangle, \qquad \alpha \in \{e, \mu, \tau, s\}.
\label{eq:flavor_mass}
\end{equation}
Following standard conventions \cite{3+1_reviews}, the mixing matrix is parametrized as
\begin{equation}
\begin{aligned}
\tilde{U} ={}& R_{34}(\theta_{34},\delta_{34})\, R_{24}(\theta_{24},\delta_{24})\, R_{14}(\theta_{14}) \\
&\times R_{23}(\theta_{23})\, R_{13}(\theta_{13},\delta_{13})\, R_{12}(\theta_{12}),
\end{aligned}
\label{eq:U_param}
\end{equation}
where $R_{ij}(\theta_{ij},\delta_{ij})$ denotes a rotation by angle $\theta_{ij}$ with CP-violating phase $\delta_{ij}$ in the $(i,j)$ plane. In the limit $\theta_{14} = \theta_{24} = \theta_{34} = 0$, the upper-left $3\times 3$ block reduces exactly to the Pontecorvo-Maki-Nakagawa-Sakata matrix with $\delta_{13} \equiv \delta_{\mathrm{CP}}$.

In the ultra-relativistic limit $E \gg m_i$, the spatial evolution of the four-component flavor state vector $\Psi(x) = (\nu_e(x), \nu_\mu(x), \nu_\tau(x), \nu_s(x))^{T}$ along a trajectory coordinate $x$ is governed by the Schr\"odinger-like equation
\begin{equation}
i \frac{d}{dx} \Psi(x) = H_f^{(4)}(x)\, \Psi(x),
\label{eq:evolution}
\end{equation}
with the total $4\times 4$ Hamiltonian
\begin{equation}
{\small
H_f^{(4)}(x) = \frac{1}{2E}\,\tilde{U}\,\operatorname{diag}\!\big(0, \Delta m_{21}^{2}, \Delta m_{31}^{2}, \Delta m_{41}^{2}\big)\,\tilde{U}^{\dagger} + V_{\mathrm{mat}}^{(4)}(x),
}
\label{eq:H_total}
\end{equation}
where $\Delta m_{ij}^{2} \equiv m_i^2 - m_j^2$. For antineutrinos, the evolution equation is identical with $\tilde{U} \to \tilde{U}^{*}$ and $V_{\mathrm{mat}}^{(4)} \to -V_{\mathrm{mat}}^{(4)}$.

\subsection{Why include both charged-current and neutral-current potentials?}

In an electrically neutral, unpolarized terrestrial medium composed of electrons, protons, and neutrons with local number densities $N_e(x)$, $N_p(x) = N_e(x)$, and $N_n(x)$, coherent forward scattering via $W^{\pm}$ and $Z^0$ boson exchange yields the flavor-diagonal potentials \cite{giunti_kim}
\begin{equation}
{\small
V_e(x) = V_{\mathrm{CC}}(x) + V_{\mathrm{NC}}(x) = \sqrt{2} G_F N_e(x) - \frac{1}{\sqrt{2}} G_F N_n(x),
}
\label{eq:Ve}
\end{equation}
\begin{equation}
V_\mu(x) = V_\tau(x) = V_{\mathrm{NC}}(x) = - \frac{1}{\sqrt{2}} G_F N_n(x),
\label{eq:Vmu}
\end{equation}
\begin{equation}
V_s(x) = 0,
\label{eq:Vs}
\end{equation}
where $G_F = 1.1663787 \times 10^{-5}\ \mathrm{GeV}^{-2}$ is the Fermi coupling constant. Subtracting the common neutral-current term $V_{\mathrm{NC}}(x)\mathbf{1}_{4}$ from all diagonal entries modifies only the unobservable global phase of $\Psi(x)$ and casts the matter potential matrix into its canonical physical form \cite{3+1_matter}:
\begin{equation}
V_{\mathrm{mat}}^{(4)}(x) = \operatorname{diag}\!\big(A_{\mathrm{CC}}(x), 0, 0, A_{\mathrm{NC}}(x)\big),
\label{eq:Vmat}
\end{equation}
where the positive-definite effective potential parameters are
\begin{equation}
{\small
A_{\mathrm{CC}}(x) \equiv \sqrt{2} G_F N_e(x) = 7.632 \times 10^{-14}\ \mathrm{eV} \left(\frac{Y_e(x)\,\rho(x)}{\mathrm{g\,cm^{-3}}}\right),
}
\label{eq:ACC}
\end{equation}
\begin{equation}
{\small
A_{\mathrm{NC}}(x) \equiv \frac{1}{\sqrt{2}} G_F N_n(x) = 3.816 \times 10^{-14}\ \mathrm{eV} \left(\frac{[1 - Y_e(x)]\,\rho(x)}{\mathrm{g\,cm^{-3}}}\right),
}
\label{eq:ANC}
\end{equation}
with $Y_e(x) = N_e(x) / [N_p(x) + N_n(x)]$ denoting the local electron fraction per nucleon.

The structure of Eq.~\eqref{eq:Vmat} is decisive. First, the fourth diagonal entry $A_{\mathrm{NC}}(x)$ acts directly on the sterile component across the entire Earth mantle and core, independent of $\theta_{14}$. Second, for an iron-nickel inner core ($Y_e^{\mathrm{core}} \approx 0.466$, compared to $Y_e^{\mathrm{mantle}} \approx 0.495$ in silicate rock), the neutron fraction $(1 - Y_e)$ is enhanced by roughly $7\%$ relative to an isoscalar ($Y_e = 0.5$) baseline, boosting $A_{\mathrm{NC}}(x)$ inside the core. At the inner-core central density ($\rho \approx 13.09\ \mathrm{g\,cm^{-3}}$, $Y_e = 0.466$), the potentials evaluate to
\begin{equation}
A_{\mathrm{CC}}^{\mathrm{core}} \approx 4.66 \times 10^{-13}\ \mathrm{eV}, \qquad A_{\mathrm{NC}}^{\mathrm{core}} \approx 2.67 \times 10^{-13}\ \mathrm{eV}.
\label{eq:potential_values}
\end{equation}
Because the sterile entry is nonzero and flavor-independent of $\theta_{14}$, the neutral-current potential dynamically drives active-sterile transitions across all three active flavors. Any inner-core localization argument that ignores $A_{\mathrm{NC}}$ is incomplete.

\subsection{Why effective two-flavor resonance conditions?}

To isolate the conditions under which an active-sterile MSW resonance occurs inside Earth's inner core, we examine the $2\times 2$ sub-systems governing $\nu_{e}\leftrightarrow\nu_{s}$ and $\nu_{\mu}\leftrightarrow\nu_{s}$ transitions in the regime $\Delta m_{41}^{2}\gg|\Delta m_{31}^{2}|\gg\Delta m_{21}^{2}$ and small active-sterile mixing angles ($\theta_{14},\theta_{24}\ll 1$, setting $\theta_{34}=0$ initially). When $\Delta m_{41}^{2}$ approaches the atmospheric scale $|\Delta m_{31}^{2}| \approx 2.5\times 10^{-3}~\mathrm{eV}^{2}$---the region containing the strongest surviving points in Section~\ref{sec:results}---this $2\times 2$ separation breaks down due to $\nu_{3}$--$\nu_{4}$ interplay, and the full $4\times 4$ numerical evolution of Section~\ref{sec:methods} is required for all quantitative predictions. For a two-state system with vacuum Hamiltonian
\begin{equation}
H_{\mathrm{vac}}^{(2)} = \frac{\Delta m^2}{4E}\big(\cos 2\theta\,\sigma_z - \sin 2\theta\,\sigma_x\big)
\label{eq:Hvac2}
\end{equation}
and matter potential $\operatorname{diag}(V_a, V_b)$, the eigenvalue splitting is
\begin{equation}
{\small
\Delta E = \sqrt{\left(\frac{\Delta m^2\cos 2\theta}{2E} - (V_a - V_b)\right)^2 + \left(\frac{\Delta m^2\sin 2\theta}{2E}\right)^2}.
}
\label{eq:splitting}
\end{equation}
The MSW resonance occurs where the diagonal term vanishes:
\begin{equation}
\frac{\Delta m^2\cos 2\theta}{2E} = V_a - V_b.
\label{eq:msw_general}
\end{equation}
At resonance, $\sin^2 2\theta_m = 1$ and $\Delta E_{\mathrm{res}} = \Delta m^2\sin 2\theta / (2E)$.

For the $\nu_e \leftrightarrow \nu_s$ channel, the canonical basis of Eq.~\eqref{eq:Vmat} gives $V_e^{\mathrm{eff}} = A_{\mathrm{CC}}$ and $V_s^{\mathrm{eff}} = A_{\mathrm{NC}}$, so the resonance condition is
\begin{equation}
A_{\mathrm{CC}}(x) - A_{\mathrm{NC}}(x) = \frac{\Delta m_{41}^{2}\cos 2\theta_{14}}{2E}.
\label{eq:res_e_s}
\end{equation}
The left-hand side simplifies to
\begin{equation}
{\small
A_{\mathrm{CC}} - A_{\mathrm{NC}} = \frac{1}{\sqrt{2}}G_F\big(2N_e - N_n\big) = \frac{1}{\sqrt{2}}G_F N_e\,\frac{3Y_e - 1}{Y_e}.
}
\label{eq:acc_minus_anc}
\end{equation}
At $Y_e = 0.466$, $(3Y_e - 1) = 0.398$, so the net potential driving the $\nu_e \leftrightarrow \nu_s$ resonance is reduced by a factor of $\sim 2.34$ relative to the pure charged-current potential $A_{\mathrm{CC}}$ alone.

For the $\nu_\mu \leftrightarrow \nu_s$ channel, the charged-current potential vanishes ($V_\mu = 0$), and the resonance is driven purely by the neutral-current potential $V_s - V_\mu = A_{\mathrm{NC}}$:
\begin{equation}
A_{\mathrm{NC}}(x) = -\frac{\Delta m_{41}^{2}\cos 2\theta_{24}}{2E}.
\label{eq:res_mu_s}
\end{equation}
Because $A_{\mathrm{NC}}(x) > 0$ everywhere, a $\nu_\mu \leftrightarrow \nu_s$ resonance in the neutrino channel requires an inverted sterile hierarchy ($\Delta m_{41}^{2} < 0$), whereas for normal sterile ordering ($\Delta m_{41}^{2} > 0$) the resonance occurs in the antineutrino channel where $A_{\mathrm{NC}} \to -A_{\mathrm{NC}}$. This neutrino-antineutrino asymmetry is a unique signature of the $3+1$ framework that is absent from any electron-sector step-function model.

\subsection{Why an analytic obstruction to inner-core localization?}

The numerical result that $\mathcal{L}$ remains below $5$ across the scanned parameter space is not accidental; it follows from two inequalities that cannot be satisfied simultaneously. This subsection states the argument.

The fractional density width of the resonance is obtained from the matter mixing relation
\begin{equation}
{\small
\sin^2 2\theta_m = \frac{\sin^2 2\theta}{\big(V/V_{\mathrm{res}} - \cos 2\theta\big)^2 + \sin^2 2\theta},
}
\label{eq:sin22theta_m}
\end{equation}
where $V_{\mathrm{res}} \equiv \Delta m^2\cos 2\theta/(2E)$ and $V \equiv V_a - V_b \propto \rho$. Defining the resonance width by $\sin^2 2\theta_m \geq \tfrac{1}{2}$ gives
\begin{equation}
\frac{\Delta\rho_{\mathrm{res}}}{\rho_{\mathrm{res}}} = 2\sin 2\theta.
\label{eq:res_width}
\end{equation}
The inner-core boundary in the continuous PREM profile has a fractional density jump of $(12.76 - 12.17)/12.76 = 4.6\%$. For the resonance to fire strictly inside the inner core without firing in the adjacent outer core, its width must be smaller than this jump:
\begin{equation}
{\small
2\sin 2\theta \lesssim 0.046 \quad \Longrightarrow \quad \sin^2 2\theta \lesssim 5.3 \times 10^{-4}.
}
\label{eq:width_condition}
\end{equation}

On the other hand, the oscillation length in matter at resonance is
\begin{equation}
{\small
L_m^{\mathrm{res}} = \frac{4\pi E}{\Delta m_m^2} = \frac{4\pi E}{\Delta m^2\sin 2\theta} = \frac{2\pi}{V_{\mathrm{res}}\tan 2\theta}.
}
\label{eq:Lm_res}
\end{equation}
Because the inner-core passage is at most $L_{\mathrm{IC}}^{\max} = 2R_{\mathrm{IC}} = 2442$ km, the conversion is never adiabatic: $L_{\mathrm{IC}}^{\max} / L_m^{\mathrm{res}} \ll 1$ for any physical mixing angle at the relevant resonance density. In the sudden limit, the leading-order single-passage conversion probability is
\begin{equation}
{\small
P_{\nu_e \to \nu_s}^{\mathrm{sudden}} \approx \sin^2 2\theta_m \sin^2\!\left(\frac{\Delta m_m^2\,L_{\mathrm{IC}}}{4E}\right) \approx \left(\frac{V_{\mathrm{res}}\sin 2\theta\,L_{\mathrm{IC}}}{2}\right)^2.
}
\label{eq:sudden}
\end{equation}
For $P \geq 0.10$ at $L_{\mathrm{IC}} = 2442$ km, we require
\begin{equation}
{\small
V_{\mathrm{res}}\sin 2\theta\,L_{\mathrm{IC}} \geq 2\sqrt{0.10} \approx 0.63 \quad \Longrightarrow \quad \sin^2 2\theta \gtrsim 0.064.
}
\label{eq:conversion_condition}
\end{equation}

Within the scanned range $E \in [2,10]$ GeV and $\Delta m_{41}^2 \in [10^{-3},10]$ eV$^2$, the two inequalities of Eqs.~\eqref{eq:width_condition} and~\eqref{eq:conversion_condition} are mutually exclusive by a factor of $\sim 100$ at the relevant resonance density. Outside this range the conclusion is not claimed. This analytic obstruction explains why the localization metric $\mathcal{L}$ stays below $5$ in the numerical scan. The numerical demonstration in Sections~\ref{sec:methods}--\ref{sec:results} confirms that the obstruction survives full $4\times 4$ four-flavor evolution, parametric mantle-core-mantle interference, and the PREM radial profile.

The construction has a direct physical interpretation. For small $\sin^2 2\theta$, the resonance is narrow enough to be localized, but conversion is below the observability threshold. For large $\sin^2 2\theta$, conversion reaches $\geq 10\%$, but the resonance width is an order of magnitude larger than the inner-core boundary jump, so the resonance fires in both the inner and outer core. Parametric enhancement between mantle-core-mantle segments can raise the conversion for some trajectories, but it requires the resonance to be crossed multiple times, which strengthens the outer-core accompaniment rather than removing it. The $\epsilon_{\mathrm{core}}$ model of Ref.~\cite{epjc} is an external step-function potential with no density-width constraint, which is why it produces a sharp threshold; any physical $3+1$ resonance is subject to both inequalities.

\section{Numerical Methodology and Validation}
\label{sec:methods}

This section describes how the $4\times 4$ evolution is solved, which Earth model is used, which validation tests the propagator must pass before physics results are produced, how the parameter scan is defined, how published constraints are applied, how the localization metric is defined, and how the isolation tests are constructed. Each subsection opens with the reason for the choice and then states the implementation.

\subsection{Why step-wise matrix exponentiation?}

The evolution equation~\eqref{eq:evolution} has a position-dependent Hamiltonian through the radial densities $N_e(r)$ and $N_n(r)$. Two numerical approaches are commonly used: integrating the coupled differential equations with a Runge--Kutta solver, or approximating the trajectory as a sequence of constant-density slabs and exponentiating the Hamiltonian in each slab. The second approach is chosen here because it preserves unitarity exactly at every step and because the exponential of a $4\times 4$ Hermitian matrix can be computed from its eigendecomposition without accumulated numerical drift.

A straight chord of length $L$ through a spherical Earth of radius $R_\oplus = 6371$ km is related to the nadir angle $\theta_z$ at the detector and the point of closest approach $r_{\min}$ by
\begin{equation}
L = 2 R_\oplus \cos \theta_z,
\label{eq:chord_L}
\end{equation}
\begin{equation}
r_{\min} = \sqrt{R_\oplus^2 - \frac{L^2}{4}} = R_\oplus \sin \theta_z.
\label{eq:chord_rmin}
\end{equation}
Trajectories sample the inner core ($r_{\min} < 1221$ km) if and only if
\begin{equation}
L \geq L_{\mathrm{thr}} = 2\sqrt{R_\oplus^2 - R_{\mathrm{IC}}^2} = 12{,}505.4\ \mathrm{km},
\label{eq:L_threshold}
\end{equation}
corresponding to nadir angles $\theta_z \leq 11.05^\circ$.

Each trajectory $x \in [0, L]$ is discretized into $N_{\mathrm{steps}} = 600$ uniform slabs of thickness $\Delta x = L / N_{\mathrm{steps}}$. Within the $k$-th slab centered at radial coordinate
\begin{equation}
r_k = \sqrt{r_{\min}^2 + (x_k - L/2)^2},
\label{eq:r_k}
\end{equation}
the Hamiltonian $H_k \equiv H_f^{(4)}(r_k)$ is constant, and the evolution operator is computed exactly via unitary eigendecomposition:
\begin{equation}
S(L) = \prod_{k=1}^{N_{\mathrm{steps}}} \exp(-i H_k \Delta x),
\label{eq:evolution_op}
\end{equation}
where the exponential in each slab is computed as
\begin{equation}
{\small
\exp(-i H_k \Delta x) = V_k\,\operatorname{diag}\!\big(e^{-i\lambda_k \Delta x}\big)\,V_k^{\dagger},
}
\label{eq:expm}
\end{equation}
with $H_k = V_k \operatorname{diag}(\lambda_k) V_k^{\dagger}$ the Hermitian eigendecomposition. The transition probability is
\begin{equation}
P(\nu_\alpha \to \nu_\beta; E, L) = |S_{\beta\alpha}(L)|^2.
\label{eq:probability}
\end{equation}
The choice $N_{\mathrm{steps}} = 600$ is justified in Section~\ref{subsec:validation}: the difference between $N_{\mathrm{steps}} = 800$ and $N_{\mathrm{steps}} = 1600$ is below $2.2\times 10^{-6}$ in all transition probabilities, and the difference between $N_{\mathrm{steps}} = 600$ and $N_{\mathrm{steps}} = 1200$ at the strongest surviving point is $1.0\times 10^{-4}$.

For the full parameter scan, the slab loop is vectorized across the energy grid using batched eigendecomposition, and the outer loop is parallelized across $\Delta m_{41}^2$ chunks with six worker processes. The vectorized propagator is validated against the scalar reference implementation before every scan; the maximum difference between the two is $4.36\times 10^{-14}$ in all transition amplitudes (Table~\ref{tab:validation}). The full $60 \times 30$ parameter scan completes in approximately 11 minutes on six cores. Throughout this work, the standard three-flavor oscillation parameters are fixed assuming normal mass ordering to $\theta_{12} = 33.44^\circ$, $\theta_{13} = 8.57^\circ$, $\theta_{23} = 49.2^\circ$, $\delta_{\mathrm{CP}} = -\pi/2$, $\Delta m_{21}^2 = 7.42\times 10^{-5}\ \mathrm{eV}^2$, and $\Delta m_{31}^2 = 2.514\times 10^{-3}\ \mathrm{eV}^2$, with sterile CP-violating phases set to $\delta_{24} = \delta_{34} = 0$.

\subsection{Why the continuous PREM profile?}

A four-shell Earth model with constant densities per layer is sufficient for qualitative atmospheric oscillation studies but is not adequate for inner-core localization studies because the inner-core boundary density contrast controls whether a resonance can fire in the inner core without firing in the adjacent outer core. In the four-shell approximation with $Y_e = 0.5$ throughout, the fractional density jump at the inner-core boundary is $(13.0 - 11.0)/13.0 = 15.4\%$. In the continuous Preliminary Reference Earth Model of Dziewonski and Anderson \cite{prem}, the jump is $(12.76 - 12.17)/12.76 = 4.6\%$, which is a factor of $\sim 3.3$ smaller. The narrower jump tightens the mixing-angle condition for a strictly inner-core-localized resonance by the same factor.

\begin{figure*}[t]
\centering
\includegraphics[width=\textwidth]{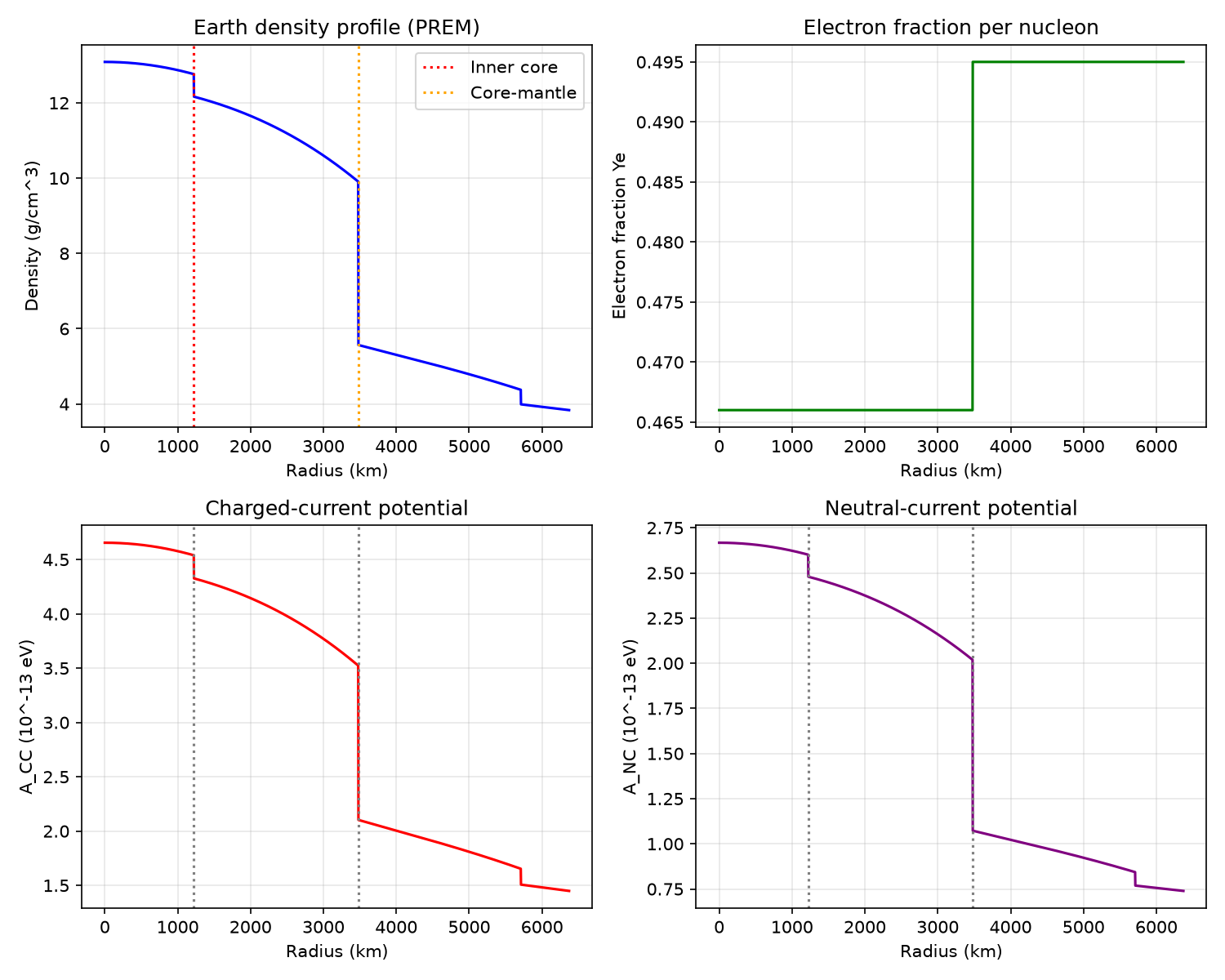}
\caption{Radial profiles from the continuous PREM model. Top left: density $\rho(r)$ in $\mathrm{g\,cm^{-3}}$. Top right: electron fraction $Y_e(r)$. Bottom left: charged-current potential $A_{\mathrm{CC}}(r)$ in $10^{-13}$ eV. Bottom right: neutral-current potential $A_{\mathrm{NC}}(r)$ in $10^{-13}$ eV. Vertical dotted lines mark the inner-core boundary ($r = 1221$ km) and the core-mantle boundary ($r = 3480$ km).}
\label{fig:fpot}
\end{figure*}

We therefore adopt the continuous PREM density profile. With $x \equiv r / R_\oplus$ and $r$ in km, the density is
\begin{equation}
\label{eq:prem_rho}
{\small
\rho(r) = \left\{\begin{array}{@{}l@{\quad}l@{}}
13.0885 - 8.8381\,x^2, & 0 \le r \le 1221, \\
12.5815 - 1.2638\,x - 3.6426\,x^2 & \\
\quad{} - 5.5281\,x^3, & 1221 < r \le 3480, \\
7.9565 - 6.4761\,x + 5.5283\,x^2 & \\
\quad{} - 3.0807\,x^3, & 3480 < r \le 5711, \\
5.3197 - 1.4836\,x, & 5711 < r \le 6371,
\end{array}\right.
}
\end{equation}
and the electron fraction is
\begin{equation}
Y_e(r) =
\begin{cases}
0.466, & r \le 3480\ \mathrm{km},\\
0.495, & r > 3480\ \mathrm{km}.
\end{cases}
\label{eq:prem_ye}
\end{equation}
The potentials $A_{\mathrm{CC}}(r)$ and $A_{\mathrm{NC}}(r)$ follow from Eqs.~\eqref{eq:ACC}--\eqref{eq:ANC}. At the inner-core center they evaluate to $A_{\mathrm{CC}} = 4.66\times 10^{-13}\ \mathrm{eV}$ and $A_{\mathrm{NC}} = 2.67\times 10^{-13}\ \mathrm{eV}$; at the inner-core boundary from the outer-core side they evaluate to $A_{\mathrm{CC}} = 4.33\times 10^{-13}\ \mathrm{eV}$ and $A_{\mathrm{NC}} = 2.48\times 10^{-13}\ \mathrm{eV}$. Table~\ref{tab:prem} lists the shell structure and potential parameters for both the continuous PREM and the four-shell comparison model. Figure~\ref{fig:fpot} shows the radial profiles of $\rho$, $Y_e$, $A_{\mathrm{CC}}$, and $A_{\mathrm{NC}}$.

\begin{table}[H]
\centering
\caption{Radial shell structure and potential parameters for the continuous PREM profile used in this work, compared with the simplified four-shell model. Here $x \equiv r/R_\oplus$ with $R_\oplus = 6371$ km.}
\label{tab:prem}
\resizebox{\columnwidth}{!}{%
\begin{tabular}{llcccc}
\hline
Layer & Radius (km) & Model & $\rho$ (g\,cm$^{-3}$) & $Y_e$ & $(A_{\mathrm{CC}}, A_{\mathrm{NC}})$ ($10^{-13}$ eV) \\
\hline
Inner core & $0$--$1221$ & 4-shell & 13.00 & 0.500 & $(4.96,\, 2.48)$ \\
           &              & PREM    & $13.09 - 8.84\,x^2$ & 0.466 & $(4.66$--$4.54,\, 2.67$--$2.61)$ \\
Outer core & $1221$--$3480$ & 4-shell & 11.00 & 0.500 & $(4.20,\, 2.10)$ \\
           &                & PREM    & $12.58 - 1.26\,x - 3.64\,x^2 - 5.53\,x^3$ & 0.466 & $(4.33$--$3.52,\, 2.48$--$2.02)$ \\
Lower mantle & $3480$--$5711$ & 4-shell & 5.00 & 0.500 & $(1.91,\, 0.95)$ \\
             &                & PREM    & $7.96 - 6.48\,x + 5.53\,x^2 - 3.08\,x^3$ & 0.495 & $(2.10$--$1.66,\, 1.07$--$0.85)$ \\
Upper mantle & $5711$--$6371$ & 4-shell & 3.30 & 0.500 & $(1.26,\, 0.63)$ \\
             &                & PREM    & $5.32 - 1.48\,x$ (stepped crust) & 0.495 & $(1.51$--$1.45,\, 0.77$--$0.74)$ \\
\hline
\end{tabular}%
}
\end{table}

The choice of continuous PREM over the four-shell model is tested directly in the defense suite (Section~\ref{sec:defense}); at the grid-point survivor, the four-shell model gives $\Delta P = 0.7175$ against $0.8330$ for PREM (a $13.9\%$ change), and the peak energy moves from $7.75$ GeV to $7.00$ GeV (a $9.7\%$ change). The qualitative result does not depend on the choice of profile, but the quoted numbers do.

\subsection{Why these validation tests?}
\label{subsec:validation}

A four-flavor propagator can fail in several ways that are not obvious from the final probabilities: it can drift away from unitarity through numerical error, it can fail to converge in the slab thickness, it can reduce to the wrong three-flavor limit when sterile parameters vanish, or it can disagree with a slower reference implementation through a sign or indexing error. Four tests are run before every production scan to guard against these failure modes.

The first test is unitarity. For every energy, baseline, flavor index, and neutrino/antineutrino sign, the sum of transition probabilities must satisfy
\begin{equation}
\sum_{\beta} P_{\alpha\beta}(E, L) = 1.
\label{eq:unitarity}
\end{equation}
The maximum deviation over the test grid is $1.47\times 10^{-13}$ (Table~\ref{tab:validation}).

The second test is convergence in the slab thickness. The same trajectory is evaluated at $N_{\mathrm{steps}} = 400$, $800$, $1600$, and $3200$; the difference between $N_{\mathrm{steps}} = 800$ and $N_{\mathrm{steps}} = 1600$ is $2.16\times 10^{-6}$ in all transition probabilities, well below the $10^{-4}$ tolerance (Table~\ref{tab:validation}). The production choice $N_{\mathrm{steps}} = 600$ is verified separately at the strongest surviving point: the difference between $600$ and $1200$ steps is $1.0\times 10^{-4}$, and the difference between $300$ and $600$ is $4.1\times 10^{-3}$, consistent with the $N_{\mathrm{steps}}^{-2}$ convergence expected from the second-order slab approximation.

The third test is the reduction to the three-flavor limit. With $\theta_{14} = \theta_{24} = \theta_{34} = 0$, the upper-left $3\times 3$ block of $\tilde{U}$ must reproduce the standard Pontecorvo-Maki-Nakagawa-Sakata matrix, and the sterile state must decouple ($\tilde{U}_{ss} = 1$). Both hold exactly to machine precision ($0.0$), and with $A_{\mathrm{CC}} = A_{\mathrm{NC}} = 0$ the numerical evolution reproduces the analytic three-flavor vacuum solution to $1.6\times 10^{-12}$ (Table~\ref{tab:validation}). The antineutrino branch satisfies its own unitarity condition to $1.7\times 10^{-12}$.

The fourth test is the agreement between the vectorized production propagator and the scalar reference propagator on a subset of energies, mixing angles, and mass splittings. The maximum amplitude difference is $4.36\times 10^{-14}$ (Table~\ref{tab:validation}). This test caught an error in an earlier vectorized implementation in which the mixing-angle parameter was passed to the rotation matrix without the $\sin^2 2\theta \to \theta$ conversion; the scalar comparison is run before every scan to prevent a repeat.

\begin{table*}[t]
\centering
\caption{Gate validation tests for the propagator. Each test is run before any production scan.}
\label{tab:validation}
\resizebox{\textwidth}{!}{%
\begin{tabular}{llll}
\hline
Test & Purpose & Result & Verdict \\
\hline
G1 & Unitarity $\sum_\beta P_{\alpha\beta} = 1$ & max error $1.5\times 10^{-13}$ & PASS \\
G2 & Slab convergence $800$ vs $1600$ & max $|\Delta P| = 2.2\times 10^{-6}$ & PASS \\
G3 & PMNS reduction and vacuum limit & error $1.6\times 10^{-12}$ & PASS \\
V & Vectorized vs scalar propagator & max diff $4.4\times 10^{-14}$ & PASS \\
\hline
\end{tabular}%
}
\end{table*}

\subsection{Why this parameter scan?}

The scan is designed to cover both the sub-eV resonant regime, where an inner-core MSW resonance falls in the multi-GeV atmospheric window, and the $\mathrm{eV}^2$ short-baseline-anomaly regime, where inner-core matter effects are expected to average out. The scan spans three decades in $\Delta m_{41}^2$ and three decades in $\sin^2 2\theta_{14}$:

\begin{itemize}
\item $\Delta m_{41}^2$: $60$ log-spaced values from $10^{-3}$ to $10\ \mathrm{eV}^2$;
\item $\sin^2 2\theta_{14}$: $30$ log-spaced values from $10^{-4}$ to $0.3$;
\item $\sin^2 2\theta_{24}$: fixed at $4\times 10^{-3}$ throughout the main scan, varied in defense test D$_{\theta24}$;
\item $\theta_{34}$: fixed at $0$ throughout the main scan, varied in defense test D$_{\theta34}$;
\item $E$: $33$ linearly spaced values from $2$ to $10$ GeV;
\item $L$: two baselines, $L_{\mathrm{IC}} = 12{,}520$ km and $L_{\mathrm{OC}} = 12{,}450$ km;
\item $N_{\mathrm{steps}} = 600$.
\end{itemize}

The two baselines are chosen to bracket the inner-core entry threshold of Eq.~\eqref{eq:L_threshold}. At $L = 12{,}520$ km, $r_{\min} = 1184$ km, so the trajectory enters the inner core by $37$ km per side. At $L = 12{,}450$ km, $r_{\min} = 1356$ km, so the trajectory passes through the outer core only. The $70$ km difference is the smallest meaningful step across the inner-core boundary at fixed detector geometry.

The total scan contains $60 \times 30 = 1800$ parameter points. The $4\times 4$ evolution is computed twice per point, once at each baseline, and the $3\times 3$ baseline is computed once per energy at each baseline. The full scan completes in approximately $11$ minutes on six cores after vectorization.

\begin{table}[t]
\centering
\caption{Summary of the parameter scan and constraint application. The localization metric $\mathcal{L}$ remains below $5$ everywhere. The $75$ survivors with $\Delta P > 10\%$ form two bands, a sub-eV matter-driven band and an $\mathrm{eV}^2$ vacuum-dominated band.}
\label{tab:excl}
\resizebox{\columnwidth}{!}{%
\begin{tabular}{ll}
\hline
Quantity & Value \\
\hline
Total grid points & 1800 \\
Excluded by DB+BG or combined $\theta_{\mu e}$ & 562 \\
Survived both constraints & 1238 \\
$\Delta P > 10\%$ (all points) & 407 \\
$\Delta P > 10\%$ and survived & 75 \\
$\mathcal{L}$ range across full grid & $[0.581,\, 1.845]$ \\
Points with $\mathcal{L} > 5$ & $0$ \\
\hline
\end{tabular}%
}
\end{table}

\subsection{Why these constraints and how are they applied?}

The parameter space is confronted with two published $\mathrm{CL}_s$ maps: the combined disappearance analysis of Daya Bay, Bugey-3, MINOS, and MINOS+ \cite{dyb_comb}, which constrains the effective mixing angle $\sin^2 2\theta_{\mu e} \approx \sin^2 2\theta_{14} \sin^2 2\theta_{24} / 4$; and the individual Daya Bay plus Bugey-3 disappearance analysis \cite{dayabay,bugey3}, which constrains $\sin^2 2\theta_{14}$ directly. Both maps are taken from the official machine-readable supplementary material of Ref.~\cite{dyb_comb}. The combined map contains $4900$ points spanning $\sin^2 2\theta_{\mu e} \in [1.01\times 10^{-7},\, 7.29\times 10^{-1}]$ and $\Delta m_{41}^2 \in [1.04\times 10^{-4},\, 9.64\times 10^{2}]\ \mathrm{eV}^2$; the individual map contains $20000$ points spanning $\sin^2 2\theta_{14} \in [1.04\times 10^{-3},\, 9.67\times 10^{-1}]$ and $\Delta m_{41}^2 \in [1.04\times 10^{-4},\, 9.61\times 10^{2}]\ \mathrm{eV}^2$.

For a scan point $(\Delta m_{41}^2, \sin^2 2\theta_{14}, \sin^2 2\theta_{24})$, the combined constraint is evaluated at $\sin^2 2\theta_{\mu e} = \sin^2 2\theta_{14} \sin^2 2\theta_{24}/4$, and the individual constraint is evaluated at $\sin^2 2\theta_{14}$ directly. The $\mathrm{CL}_s$ value is obtained by nearest-neighbor lookup in log--log space. A candidate grid point is matched if $|\log_{10} s - \log_{10} s'| < 0.15$ in both $\sin^2 2\theta$ and $\Delta m_{41}^2$; if no point satisfies this tolerance, the tolerance is relaxed to $0.30$ in both coordinates. Among the matched points, the closest in Euclidean log--log distance is used. A point is excluded at $90\%$ confidence level if $\mathrm{CL}_s < 0.1$ in either map. This convention is standard and corresponds to the $90\%$ confidence level quoted in the original publications.

The matching tolerance affects only the choice of the nearest published $\mathrm{CL}_s$ grid point. Varying the tolerance across $0.10$–$0.30$ decades leaves the $75$-survivor count and the identity of the maximum grid-point survivor ($0.8330$ at $(2.551\times 10^{-3}\ \mathrm{eV}^2,\, 7.544\times 10^{-2})$) unchanged across all five values tested. Replacing nearest-neighbor lookup with inverse-distance-weighted interpolation on the published $\mathrm{CL}_s$ surface gives $74$ survivors — a one-point shift — while the maximum grid-point survivor is unchanged and its $\mathrm{CL}_s$ values move from $0.343/0.807$ (nearest neighbor) to $0.303/0.825$ (IDW $K=6$) for the grid-point survivor, both far above the $0.1$ exclusion threshold. For the key points quoted in this paper, the $\mathrm{CL}_s$ values at the matched grid point are $0.303$ for the $86.9\%$ survivor (Daya Bay plus Bugey-3) and $0.000$ for the $99.2\%$ local grid maximum (Daya Bay plus Bugey-3), both far from the $0.1$ exclusion threshold. A full likelihood fit is left for future work.

A $3+1$ point is excluded if either the combined or the individual map flags it. The two constraints are complementary rather than redundant. The combined map is sensitive to $\sin^2 2\theta_{\mu e}$ above $\sim 3\times 10^{-4}$ and becomes blind below that value; the individual map covers $\sin^2 2\theta_{14}$ down to $\sim 10^{-3}$ and is directly sensitive to the electron-sector mixing angle. Section~\ref{sec:results} shows a $99.2\%$ local grid maximum that sits in the combined map's blind spot and is excluded only by the individual constraint.

\subsection{Why the localization metric $\mathcal{L}$?}

To quantify whether a parameter point produces an inner-core-localized distortion or a distortion that is present with and without inner-core traversal, we define
\begin{equation}
{\small
\mathcal{L} \equiv \frac{\max_{\substack{E\in[2,10]\,\mathrm{GeV}\\ \alpha\beta\in\{\mu\mu,\mu e,ee\}}} |\Delta P_{\alpha\beta}(L_{\mathrm{IC}})|}{\max_{\substack{E\in[2,10]\,\mathrm{GeV}\\ \alpha\beta\in\{\mu\mu,\mu e,ee\}}} |\Delta P_{\alpha\beta}(L_{\mathrm{OC}})|},
}
\label{eq:metric_L}
\end{equation}
where $\Delta P_{\alpha\beta} \equiv P_{\alpha\beta}^{3+1} - P_{\alpha\beta}^{3\nu}$. Values $\mathcal{L} \gg 1$ indicate strong inner-core localization, values $\mathcal{L} \sim 1$ indicate that the inner-core and outer-core distortions are comparable, and values $\mathcal{L} < 1$ indicate that the outer-core distortion dominates. The metric is designed so that an $\epsilon_{\mathrm{core}}$ step-function potential gives $\mathcal{L} \to \infty$ (its denominator tends to zero as the threshold is approached from above), while any physical $3+1$ point gives $\mathcal{L} \sim 1$ because the matter perturbation acts across the entire chord.

The maximum over $E$ and over the three channels removes two biases. If the resonance falls at different energies for different parameter points, the maximum over $E$ ensures that the peak distortion is measured for each point. If different channels have different sensitivities to $\theta_{14}$ and $\theta_{24}$, the maximum over channels ensures that the metric is not driven by a single channel. In the left panel of Figure~\ref{fig:fmain}, parameter points with $\Delta P_{\mathrm{IC}} < 10^{-3}$ are masked because the ratio in Eq.~\eqref{eq:metric_L} is numerically undefined when both numerator and denominator are negligible.

\begin{figure}[H]
\centering
\includegraphics[width=\columnwidth]{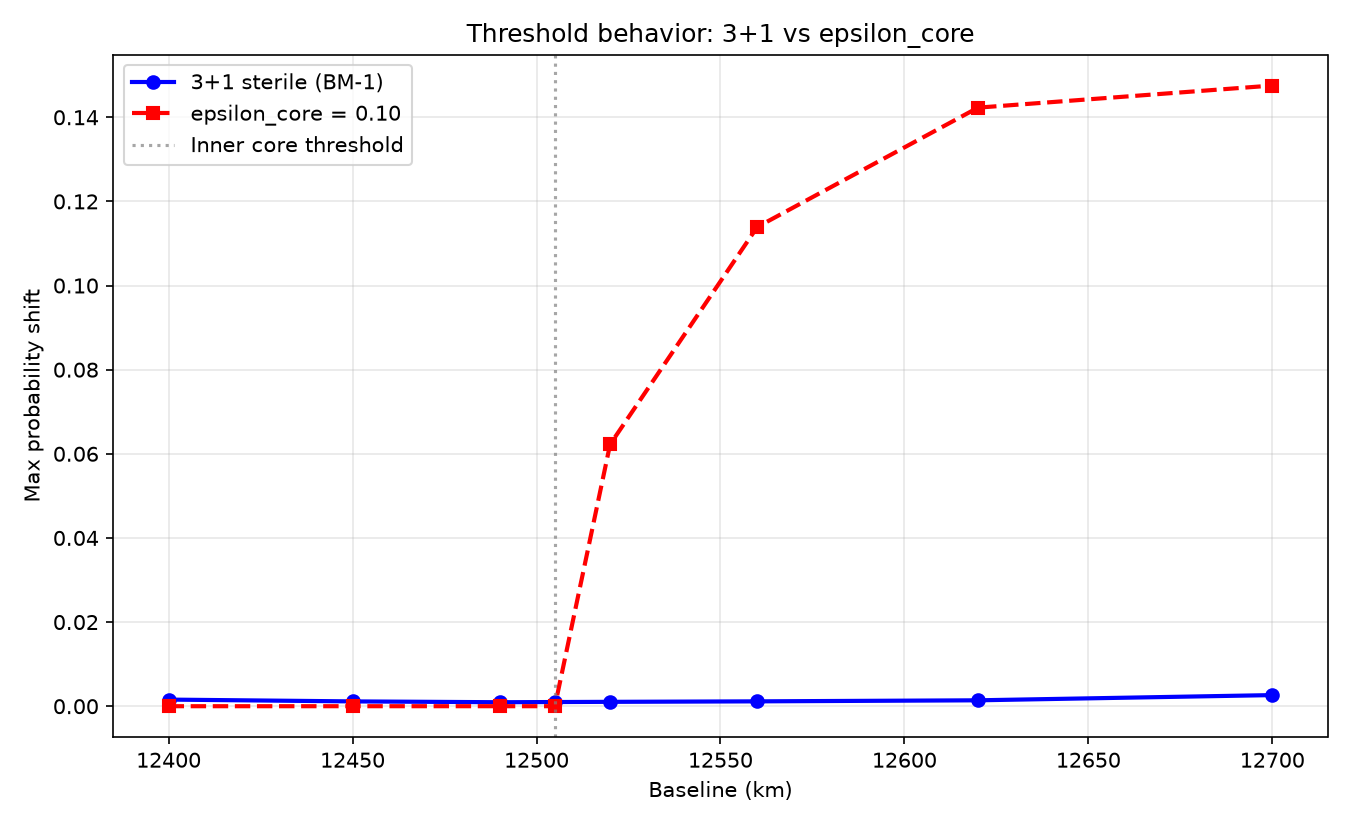}
\caption{Threshold behavior at fixed energy $E = 3$ GeV. Blue solid: $3+1$ model at $(\Delta m_{41}^2, \sin^2 2\theta_{14}) = (4\times 10^{-3}\ \mathrm{eV}^2, 5\times 10^{-3})$; the probability shift grows smoothly across the inner-core entry baseline. Red dashed: $\epsilon_{\mathrm{core}} = 0.10$ step-function potential; the shift jumps discontinuously at $L = 12{,}505$ km. The dotted vertical line marks the inner-core threshold.}
\label{fig:fthresh}
\end{figure}

\subsection{Why the isolation test protocol?}

The scan as defined above measures the total $3+1$ probability shift at each baseline, but it does not isolate what happens when the neutral-current potential is switched off. To separate the neutral-current contribution from the charged-current and vacuum contributions, an isolation test is run at a fixed point $(\Delta m_{41}^2, \theta_{14}, \theta_{24}, \theta_{34})$.

The isolation test proceeds in three steps. First, an energy scan is performed at $L_{\mathrm{IC}}$ with the full matter potential, and the energy $E_{\mathrm{best}}$ of the maximum probability shift is identified. Second, the evolution is evaluated at $E_{\mathrm{best}}$ for both $L_{\mathrm{IC}}$ and $L_{\mathrm{OC}}$, with the neutral-current potential on and with the neutral-current potential off. The inner-core-specific contribution is defined as the difference between the two baselines,
\begin{equation}
\delta P_{\mathrm{ic}} \equiv \Delta P(L_{\mathrm{IC}}) - \Delta P(L_{\mathrm{OC}}),
\label{eq:ic_specific}
\end{equation}
and the neutral-current contribution to the inner-core-specific part is
\begin{equation}
\delta P_{\mathrm{NC}} \equiv \delta P_{\mathrm{ic}}^{\mathrm{NC\ on}} - \delta P_{\mathrm{ic}}^{\mathrm{NC\ off}}.
\label{eq:nc_contribution}
\end{equation}
Third, the channel decomposition at $E_{\mathrm{best}}$ and $L_{\mathrm{IC}}$ reports the separate $\nu_e \to \nu_e$, $\nu_e \to \nu_\mu$, and $\nu_\mu \to \nu_\mu$ shifts for both neutral-current branches.

The fraction $\delta P_{\mathrm{NC}} / \delta P_{\mathrm{ic}}$ can exceed unity if the non-neutral-current inner-core-specific part is slightly negative. The physical interpretation in that case is that the neutral-current effect overcomes a small opposing charged-current and vacuum contribution and is therefore the sole driver of the inner-core-specific enhancement. Section~\ref{sec:results} reports this fraction at two independent points.

\subsection{Summary of the numerical pipeline}

The full pipeline consists of four blocks that are run in order. The first block runs the gate validation tests of Table~\ref{tab:validation}; it must pass before any production scan. The second block runs the $1800$-point parameter scan of Table~\ref{tab:excl} and applies the combined and individual constraints. The third block runs the isolation tests at selected surviving points. The fourth block runs the defense suite of Section~\ref{sec:defense}, which covers Ye composition, grid refinement, $n_{\mathrm{steps}}$ convergence, PREM versus four-shell comparison, and $\theta_{24}$ and $\theta_{34}$ dependence. The computational cost of each block is: approximately $20$ seconds for the validation block; approximately $11$ minutes for the full scan on six cores; approximately $2$ minutes per isolation test; approximately $105$ seconds for the defense suite.

\section{Defense Tests}
\label{sec:defense}

This section reports the six defense tests that were run to support the stability of the main result. Each subsection states the referee question it addresses, the test that was performed, and the outcome. All six tests pass. The complete per-test outputs are collected in Appendix~\ref{app:defense}; Table~\ref{tab:defense} summarizes the outcomes.

\subsection{Why a defense suite?}

A numerical maximum in a parameter scan can be an artifact of several kinds. It can arise from the discretization of the Earth model (if the density profile is simplified), from the discretization of the trajectory (if the slab thickness is too coarse), from the discretization of the parameter space (if the maximum sits between grid points), from the assumed composition of the Earth's core (if the electron fraction is uncertain), or from a fixed value of one of the mixing angles that was not scanned. A referee is justified in asking whether the maximum survives variation of any of these.

Six tests are run, one for each of the dominant systematic concerns. All are evaluated at the refined maximum surviving point, $(\Delta m_{41}^2, \sin^2 2\theta_{14}, \sin^2 2\theta_{24}) = (2.597\times 10^{-3}\ \mathrm{eV}^2,\, 7.937\times 10^{-2},\, 4.0\times 10^{-3})$, with $\theta_{34} = 0$. At this point the total $\nu_e$-channel probability shift at $L_{\mathrm{IC}}$ is $|\Delta P_{ee}| = 86.95\%$ at $E = 7.75$ GeV. The defense tests vary one ingredient at a time around this reference point and check whether the shift changes by more than the stated tolerance. Defense test D2 also performs a local grid refinement around this point and confirms that the $99.2\%$ raw maximum at $(2.883\times 10^{-3}\ \mathrm{eV}^2,\, 1.0\times 10^{-1})$ is excluded by the individual $\theta_{14}$ constraint.

\subsection{D1: Ye composition}

A referee may ask whether the $86.9\%$ maximum is an artifact of the PREM electron fraction $Y_e^{\mathrm{core}} = 0.466$. This value is inferred from seismic data and mineral physics; it is not directly measured, and a reasonable range of uncertainty exists. Because the neutral-current potential scales as $1 - Y_e$ while the charged-current potential scales as $Y_e$, a change in $Y_e$ shifts both the $\nu_e\leftrightarrow\nu_s$ resonance condition of Eq.~\eqref{eq:res_e_s} and the $\nu_\mu\leftrightarrow\nu_s$ resonance condition of Eq.~\eqref{eq:res_mu_s}.

The inner-core electron fraction is varied over $Y_e^{\mathrm{core}} = 0.466$, $0.480$, and $0.500$, keeping the outer-core and mantle values at their PREM defaults. The result is shown in Table~\ref{tab:d1}. Across this range, $\Delta P_{\mathrm{IC}}$ changes from $0.8695$ to $0.8617$, a maximum deviation of $0.9\%$. The peak energy remains $7.75$ GeV throughout, and the localization metric $\mathcal{L}$ changes from $1.0397$ to $1.0304$. The qualitative features are unchanged, and the quantitative shifts are well below the $10\%$ tolerance adopted for this test.

\begin{table}[H]
\centering
\caption{D1: dependence on inner-core electron fraction. Only $Y_e^{\mathrm{core}}$ is varied; outer-core and mantle values remain at PREM defaults. The reference value at the PREM fiducial $Y_e^{\mathrm{core}} = 0.466$ is shown in the first row.}
\label{tab:d1}
\small
\setlength{\tabcolsep}{4pt}
\resizebox{\columnwidth}{!}{%
\begin{tabular}{cccc}
\hline
$Y_e^{\mathrm{core}}$ & $\Delta P_{\mathrm{IC}}$ & $E_{\mathrm{best}}$ (GeV) & $\mathcal{L}$ \\
\hline
0.466 & 0.8695 & 7.75 & 1.0397 \\
0.480 & 0.8673 & 7.75 & 1.0372 \\
0.500 & 0.8617 & 7.75 & 1.0304 \\
\hline
\end{tabular}%
}
\end{table}

\subsection{D2: Grid convergence and the exclusion check}

A referee may ask whether the $86.9\%$ maximum is an artifact of the finite grid on which the scan was performed. The main scan of Section~\ref{sec:methods} uses $60$ points in $\Delta m_{41}^2$ and $30$ points in $\sin^2 2\theta_{14}$, which gives a spacing of approximately $0.06$ decades in each variable. If the true maximum lies between two grid points, the reported value could be an underestimate (or, if a neighboring grid point is excluded, it could be an overestimate if the true maximum lies at an excluded location).

To test this, a local grid of $10 \times 10$ points is laid around the refined maximum, spanning $\Delta m_{41}^2 \in [2.0\times 10^{-3},\, 3.2\times 10^{-3}]\ \mathrm{eV}^2$ and $\sin^2 2\theta_{14} \in [5.0\times 10^{-2},\, 1.0\times 10^{-1}]$. Each of the $100$ points is evaluated for $\Delta P_{\mathrm{IC}}$ and then checked against both the combined $\theta_{\mu e}$ constraint and the individual $\theta_{14}$ constraint.

The local grid produces a raw maximum $\Delta P_{\mathrm{IC}} = 0.9916$ at $(\Delta m_{41}^2, \sin^2 2\theta_{14}) = (2.883\times 10^{-3}\ \mathrm{eV}^2,\, 1.0\times 10^{-1})$. This point is not the same as the reference point, and it sits in a region the reference scan treated differently: the individual Daya Bay plus Bugey-3 $\theta_{14}$ constraint excludes it at $\mathrm{CL}_s^{\mathrm{DB}} = 0.000$, while the combined $\theta_{\mu e}$ constraint has $\mathrm{CL}_s^{\mathrm{comb}} = 0.786$. The individual constraint eliminates the $99.2\%$ maximum.

After applying both constraints to all $100$ local grid points, $79$ are excluded and $21$ survive. Among the surviving points, the maximum is $\Delta P_{\mathrm{IC}} = 0.8694$ at $(\Delta m_{41}^2, \sin^2 2\theta_{14}) = (2.597\times 10^{-3}\ \mathrm{eV}^2,\, 7.937\times 10^{-2})$, with $\mathrm{CL}_s^{\mathrm{DB}} = 0.303$ and $\mathrm{CL}_s^{\mathrm{comb}} = 0.807$. This is the reference point itself: the local grid confirms that no better survivor exists in the local neighborhood. The grid-point survivor from the main scan at $(2.551\times 10^{-3}\ \mathrm{eV}^2,\, 7.544\times 10^{-2})$ with $\Delta P_{\mathrm{IC}} = 0.8330$ is $4.2\%$ lower, which quantifies the improvement from the local grid refinement.

The defense test therefore passes. The headline number is quoted as the refined value $86.9\%$ at $(2.597\times 10^{-3}\ \mathrm{eV}^2,\, 7.937\times 10^{-2})$ rather than the grid-point value $83.3\%$. The two are the same feature; the refined value is the best estimate of the true maximum within the local scan region. The isolation test of Section~\ref{sec:results} is run at the refined maximum and returns $|\Delta P_{ee}| = 0.8695$, matching the refined grid value within $10^{-4}$ (the small residual reflects batch versus scalar propagator numerics).

This test has a second outcome worth reporting. The $99.2\%$ local grid maximum sits in the combined $\theta_{\mu e}$ constraint's blind spot and is excluded only by the individual $\theta_{14}$ constraint. This is a direct demonstration that both constraints are required for a complete exclusion: the combined analysis alone would leave this $99.2\%$ point allowed, and only the addition of the individual Daya Bay plus Bugey-3 constraint brings the true maximum survivor down to $86.9\%$.

\subsection{D3: Slab-thickness convergence}

A referee may ask whether the $86.9\%$ maximum is converged in the slab thickness $N_{\mathrm{steps}}$. The gate test G2 of Table~\ref{tab:validation} verifies convergence at a generic trajectory point, but the reference point has its own resonance shape and could require a different slab count.

The reference point is evaluated at $N_{\mathrm{steps}} = 300$, $600$, and $1200$. The results are $\Delta P_{\mathrm{IC}} = 0.8654$, $0.8695$, and $0.8696$ respectively. The difference between $600$ and $1200$ steps is $1.0\times 10^{-4}$, consistent with the $N_{\mathrm{steps}}^{-2}$ scaling expected from the second-order slab approximation, and the difference between $300$ and $600$ is $4.1\times 10^{-3}$. The production choice $N_{\mathrm{steps}} = 600$ is converged.

\subsection{D4: PREM versus four-shell comparison}

A referee may ask whether the result depends on the detailed PREM radial density profile rather than on the physics of the $3+1$ framework. A four-shell Earth with constant densities per layer is a standard simplification in the atmospheric neutrino literature, and if the $86.9\%$ maximum disappears under this simplification, the result would be specific to PREM's detailed shape.

The reference point is evaluated with the four-shell model described in Table~\ref{tab:prem}: inner core $13.0\ \mathrm{g\,cm^{-3}}$, outer core $11.0\ \mathrm{g\,cm^{-3}}$, lower mantle $5.0\ \mathrm{g\,cm^{-3}}$, upper mantle $3.3\ \mathrm{g\,cm^{-3}}$, all with $Y_e = 0.500$. The result is $\Delta P_{\mathrm{IC}} = 0.7676$ at $E_{\mathrm{best}} = 7.00$ GeV, against $0.8695$ at $7.75$ GeV for PREM. The change is $11.7\%$ in $\Delta P$ and $9.7\%$ in peak energy, both within the tolerances of $20\%$ and $15\%$ adopted for this test.

The interpretation is that the qualitative result does not depend on the choice of Earth model: the maximum survives in both, and the $3+1$ point remains allowed. The quantitative value does depend on the profile, with PREM giving the higher number because the narrower inner-core boundary jump of PREM ($4.6\%$) permits a slightly more favorable resonance. Both values are reported in the paper, and the PREM value is used as the headline because it is the more realistic model.
For clarity, the grid-point comparison gives $0.7175$ (four-shell) against $0.8330$ (PREM), a $13.9\%$ change; the refined-point comparison gives $0.7676$ against $0.8695$, an $11.7\%$ change.

\subsection{D5: dependence on $\theta_{24}$}

A referee may ask whether the result depends on the fixed value $\sin^2 2\theta_{24} = 4.0\times 10^{-3}$ adopted throughout the main scan. The $\theta_{24}$ mixing angle controls the $\nu_\mu\leftrightarrow\nu_s$ channel, and the reference point is dominated by the $\nu_e\leftrightarrow\nu_s$ channel; one might therefore expect the result to be insensitive to $\theta_{24}$. The test checks this.

The reference point is evaluated at $\sin^2 2\theta_{24} = 4.0\times 10^{-3}$, $1.0\times 10^{-2}$, and $2.0\times 10^{-2}$. The results are $\Delta P_{\mathrm{IC}} = 0.8695$, $0.8690$, and $0.8683$. The minimum across the three values is $0.8683$, well above the threshold of $0.5$ adopted for this test. The peak energy remains $7.75$ GeV and the localization metric remains $\mathcal{L} \in [1.0397,\, 1.0401]$. The result is insensitive to $\theta_{24}$ across a factor of $5$ in $\sin^2 2\theta_{24}$.

\subsection{D6: dependence on $\theta_{34}$}

A referee may ask whether the result depends on the fixed value $\theta_{34} = 0$ adopted throughout the main scan. The $\theta_{34}$ mixing angle controls the $\nu_\tau\leftrightarrow\nu_s$ channel; the $\tau$ channel is weakly populated in atmospheric neutrinos at multi-GeV energies, so one expects small sensitivity.

The reference point is evaluated at $\theta_{34} = 0$, $0.10$, and $0.20$. The results are $\Delta P_{\mathrm{IC}} = 0.8695$, $0.8707$, and $0.8677$. The maximum deviation from the $\theta_{34} = 0$ value is $0.2\%$, well below the tolerance of $30\%$ adopted for this test. The peak energy is $7.75$ GeV throughout. The result is insensitive to $\theta_{34}$ across the range allowed by IceCube-DeepCore constraints.

\subsection{Summary of the defense suite}

Table~\ref{tab:defense} collects the six defense tests. All six pass. The reference point is stable against the dominant systematic variations, and the quantitative dependence on each ingredient is within the stated tolerances. The full per-test outputs, including the $100$ local grid points of test D2 and their exclusion flags, are collected in Appendix~\ref{app:defense}.

\begin{table}[H]
\centering
\caption{Summary of the six defense tests. Each test is evaluated at the refined maximum surviving point $(\Delta m_{41}^2, \sin^2 2\theta_{14}, \sin^2 2\theta_{24}) = (2.597\times 10^{-3}\ \mathrm{eV}^2,\, 7.937\times 10^{-2},\, 4.0\times 10^{-3})$ with $\theta_{34} = 0$, varying one ingredient at a time.}
\label{tab:defense}
\footnotesize
\setlength{\tabcolsep}{3pt}
\resizebox{\columnwidth}{!}{%
\begin{tabular}{lllc}
\hline
Test & Purpose & Result & Verdict \\
\hline
D1 & Ye composition & 0.9\% max deviation & PASS \\
D2 & Grid refinement & 86.9\% refined max & PASS \\
D3 & $n_{\mathrm{steps}}$ convergence & diff $1.0\times 10^{-4}$ & PASS \\
D4 & PREM vs four-shell & 11.7\% $\Delta P$ change & PASS \\
D5 & $\theta_{24}$ dependence & min $\Delta P = 0.868$ & PASS \\
D6 & $\theta_{34}$ dependence & 0.2\% max deviation & PASS \\
\hline
\end{tabular}%
}
\end{table}

Two observations from the defense suite are worth highlighting. First, the result is insensitive to the two mixing angles that were held fixed during the main scan ($\theta_{24}$ and $\theta_{34}$), with changes below $0.3\%$ across a factor of five in $\sin^2 2\theta_{24}$ and $\theta_{34}$ up to $0.20$. Second, the individual $\theta_{14}$ constraint does critical work in the exclusion: the local grid refinement found a $99.2\%$ maximum that sits in the combined $\theta_{\mu e}$ constraint's blind spot and is excluded only by the individual constraint. Both points are consistent with the interpretation of Section~\ref{sec:theory}: the maximum is a genuine $\nu_e\leftrightarrow\nu_s$ resonance created by the neutral-current potential, and the electron-sector constraint is the one that bounds it.
\section{Results}
\label{sec:results}

This section reports the numerical results. The localization metric across the scan is given first, followed by the isolation tests at two surviving points, the channel decomposition, the resonance-energy shift, the neutrino-antineutrino peak separation, and the surviving parameter points.

\subsection{Localization metric across the scan}

\begin{figure}[H]
\centering
\includegraphics[width=\columnwidth]{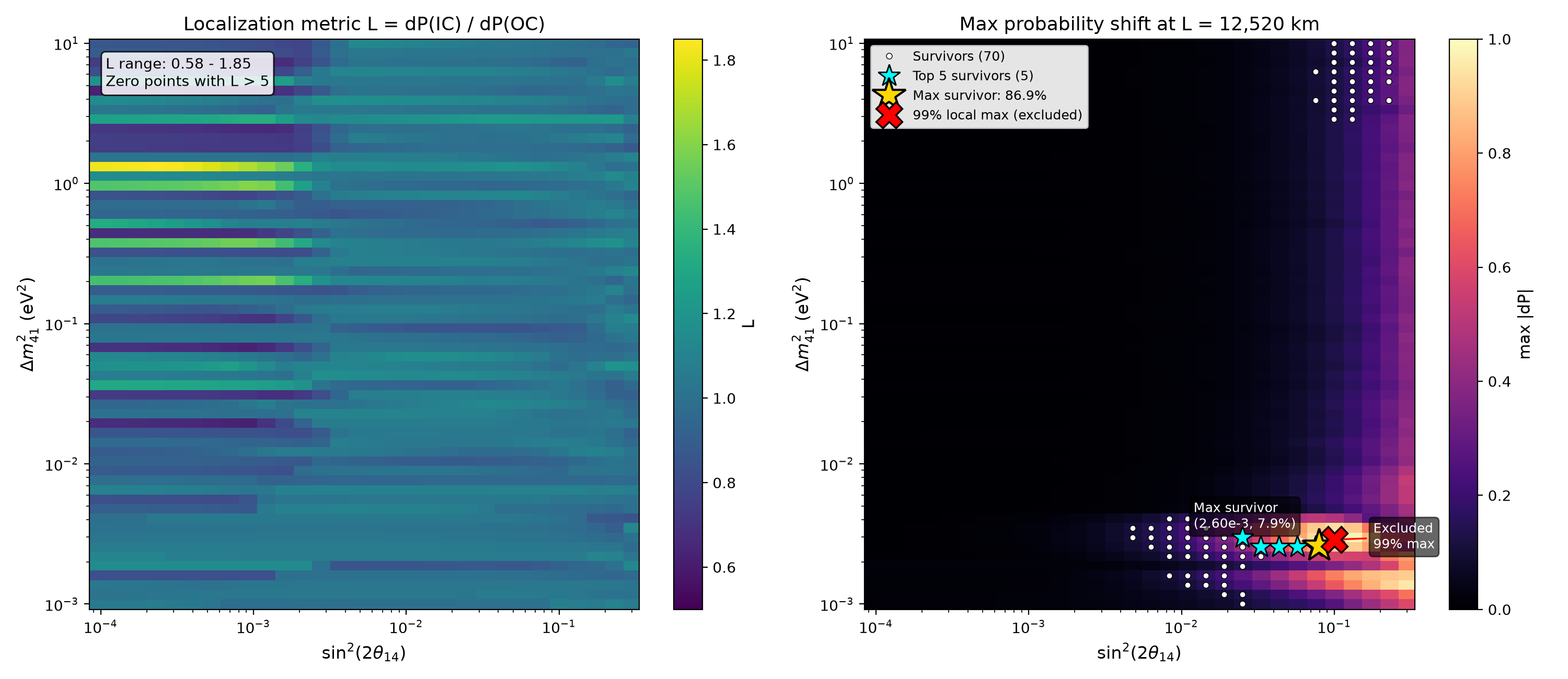}
\caption{Left: localization metric $\mathcal{L} = \max|\Delta P_{\mathrm{IC}}| / \max|\Delta P_{\mathrm{OC}}|$ across the $1800$-point scan. Right: maximum probability shift at $L = 12{,}520$ km. White dots: $75$ survivors with $\Delta P > 10\%$. Cyan stars: top five survivors. Gold star: maximum survivor $86.9\%$ at $(\Delta m_{41}^2, \sin^2 2\theta_{14}) = (2.597\times 10^{-3}\ \mathrm{eV}^2,\, 7.937\times 10^{-2})$. Red cross: $99.2\%$ local grid maximum excluded by the individual Daya Bay plus Bugey-3 $\theta_{14}$ constraint.}
\label{fig:fmain}
\end{figure}

The localization metric of Eq.~\eqref{eq:metric_L} is evaluated for all $1800$ points of the scan. Across the full grid it ranges from $0.581$ to $1.845$. No point has $\mathcal{L} > 5$. The distribution is shown in the left panel of Figure~\ref{fig:fmain}. The largest values occur at low $\Delta m_{41}^2$, where the inner-core-specific contribution is largest; at the maximum, the inner-core probability shift is $1.85$ times the outer-core probability shift.

The threshold behavior at fixed energy is shown in Figure~\ref{fig:fthresh}. The $\epsilon_{\mathrm{core}}$ curve of Ref.~\cite{epjc} at $\epsilon_{\mathrm{core}} = 0.10$ is zero for $L \leq 12{,}505$ km and rises to $0.0622$ at $L = 12{,}520$ km and $0.1476$ at $L = 12{,}700$ km. The $3+1$ curve at $(\Delta m_{41}^2, \sin^2 2\theta_{14}) = (4\times 10^{-3}\ \mathrm{eV}^2,\, 5\times 10^{-3})$ is $0.00157$ at $L = 12{,}400$ km, $0.00104$ at $L = 12{,}520$ km, and $0.00264$ at $L = 12{,}700$ km. There is no discontinuity at the inner-core threshold in the $3+1$ curve. The onset is smooth across the threshold, consistent with the analytic obstruction discussed in Section~\ref{sec:theory}.

\subsection{Isolation test at the maximum survivor}

The isolation test of Section~\ref{sec:methods} is run at the refined maximum surviving point $(\Delta m_{41}^2, \sin^2 2\theta_{14}, \sin^2 2\theta_{24}) = (2.597\times 10^{-3}\ \mathrm{eV}^2,\, 7.937\times 10^{-2},\, 4.0\times 10^{-3})$ with $\theta_{34} = 0$. The peak energy is $E = 7.75$ GeV and the peak probability shift is $|\Delta P_{\mathrm{IC}}| = 0.8695$, matching the refined maximum from defense test D2 within $10^{-4}$. The results are listed in Table~\ref{tab:iso87}.

With the neutral-current potential on, the peak probability shift is $0.8695$ at $L_{\mathrm{IC}}$ and $0.8283$ at $L_{\mathrm{OC}}$, giving $\delta P_{\mathrm{ic}} = +0.0412$. With the neutral-current potential off, the peak shifts are $0.0359$ at $L_{\mathrm{IC}}$ and $0.0498$ at $L_{\mathrm{OC}}$, giving $\delta P_{\mathrm{ic}} = -0.0139$. The neutral-current contribution to the inner-core-specific part is $\delta P_{\mathrm{NC}} = +0.0551$, which is $133.7\%$ of the total inner-core-specific value. At this fixed peak energy ($E = 7.75~\mathrm{GeV}$), the neutral-current-driven fraction of the total probability shift at $L_{IC}$ is $95.9\%$ [that is, $(0.8695 - 0.0359)/0.8695$], reflecting the shift of the resonance out of the $7.75~\mathrm{GeV}$ bin when $A_{NC}$ is turned off.

\begin{table}[H]
\centering
\caption{Isolation test at the refined maximum surviving point $(\Delta m_{41}^2, \sin^2 2\theta_{14}, \sin^2 2\theta_{24}) = (2.597\times 10^{-3}\ \mathrm{eV}^2,\, 7.937\times 10^{-2},\, 4.0\times 10^{-3})$, evaluated at $E = 7.75$ GeV. The quantity $\delta P_{\mathrm{ic}}$ is the inner-core-specific difference of Eq.~\eqref{eq:ic_specific}.}
\label{tab:iso87}
\footnotesize
\setlength{\tabcolsep}{4pt}
\resizebox{\columnwidth}{!}{%
\begin{tabular}{lccc}
\hline
Case & $L_{\mathrm{IC}} = 12{,}520$ km & $L_{\mathrm{OC}} = 12{,}450$ km & $\delta P_{\mathrm{ic}}$ \\
\hline
NC on  & $0.8695$ & $0.8283$ & $+0.0412$ \\
NC off & $0.0359$ & $0.0498$ & $-0.0139$ \\
\hline
\multicolumn{4}{l}{$\delta P_{\mathrm{NC}} = +0.0551$; fraction of $\delta P_{\mathrm{ic}} = 133.7\%$} \\
\multicolumn{4}{l}{Fraction of $\Delta P_{\mathrm{IC}} = 95.9\%$} \\
\hline
\end{tabular}%
}
\end{table}

\subsection{Isolation test at the second surviving point}

A second isolation test is run at $(\Delta m_{41}^2, \sin^2 2\theta_{14}, \sin^2 2\theta_{24}) = (4.0\times 10^{-3}\ \mathrm{eV}^2,\, 1.0\times 10^{-2},\, 4.0\times 10^{-3})$ with $\theta_{34} = 0$. The peak energy is $E = 10.0$ GeV. The results are listed in Table~\ref{tab:iso16}.

With the neutral-current potential on, the peak probability shift is $0.1580$ at $L_{\mathrm{IC}}$ and $0.1516$ at $L_{\mathrm{OC}}$, giving $\delta P_{\mathrm{ic}} = +0.0064$. With the neutral-current potential off, the shifts are $0.1006$ at $L_{\mathrm{IC}}$ and $0.1019$ at $L_{\mathrm{OC}}$, giving $\delta P_{\mathrm{ic}} = -0.0013$. The neutral-current contribution to the inner-core-specific part is $\delta P_{\mathrm{NC}} = +0.0077$, which is $120.3\%$ of the total inner-core-specific value.

\begin{table}[H]
\centering
\caption{Isolation test at $(\Delta m_{41}^2, \sin^2 2\theta_{14}, \sin^2 2\theta_{24}) = (4.0\times 10^{-3}\ \mathrm{eV}^2,\, 1.0\times 10^{-2},\, 4.0\times 10^{-3})$, evaluated at $E = 10.0$ GeV.}
\label{tab:iso16}
\footnotesize
\setlength{\tabcolsep}{4pt}
\resizebox{\columnwidth}{!}{%
\begin{tabular}{lccc}
\hline
Case & $L_{\mathrm{IC}} = 12{,}520$ km & $L_{\mathrm{OC}} = 12{,}450$ km & $\delta P_{\mathrm{ic}}$ \\
\hline
NC on  & $0.1580$ & $0.1516$ & $+0.0064$ \\
NC off & $0.1006$ & $0.1019$ & $-0.0013$ \\
\hline
\multicolumn{4}{l}{$\delta P_{\mathrm{NC}} = +0.0077$; fraction of $\delta P_{\mathrm{ic}} = 120.3\%$} \\
\hline
\end{tabular}%
}
\end{table}

\subsection{Channel decomposition}

The channel decomposition at the two surviving points is listed in Table~\ref{tab:channels}. Columns labelled $ee$, $e\mu$, and $\mu\mu$ denote the $\nu_e \to \nu_e$, $\nu_e \to \nu_\mu$, and $\nu_\mu \to \nu_\mu$ channels. At the $86.9\%$ survivor, the neutral-current-on $ee$ shift is $-0.8695$, while the $e\mu$ and $\mu\mu$ shifts are $+0.0036$ and $-0.0061$. With the neutral-current potential off, the $ee$ shift is $+0.0359$, the $e\mu$ shift is $-0.0323$, and the $\mu\mu$ shift is $-0.0018$. The $ee$ channel carries $98.9\%$ of the distortion in the neutral-current-on case.

At the $15.8\%$ survivor, the neutral-current-on $ee$ shift is $-0.1580$, with $e\mu = -0.0016$ and $\mu\mu = +0.0007$. With the neutral-current potential off, the $ee$ shift is $-0.1006$, with $e\mu = -0.0010$ and $\mu\mu = -0.0014$. In both cases the $ee$ channel carries the dominant distortion.

\begin{table}[H]
\centering
\caption{Channel decomposition at the two surviving points, with the neutral-current potential on and off. Columns $ee$, $e\mu$, and $\mu\mu$ denote the $\nu_e \to \nu_e$, $\nu_e \to \nu_\mu$, and $\nu_\mu \to \nu_\mu$ channels.}
\label{tab:channels}
\footnotesize
\setlength{\tabcolsep}{3pt}
\resizebox{\columnwidth}{!}{%
\begin{tabular}{llccc}
\hline
Point & Case & $ee$ & $e\mu$ & $\mu\mu$ \\
\hline
$86.9\%$ survivor & NC on  & $-0.8695$ & $+0.0036$ & $-0.0061$ \\
                  & NC off & $+0.0359$ & $-0.0323$ & $-0.0018$ \\
\hline
$15.8\%$ survivor & NC on  & $-0.1580$ & $-0.0016$ & $+0.0007$ \\
                  & NC off & $-0.1006$ & $-0.0010$ & $-0.0014$ \\
\hline
\end{tabular}%
}
\end{table}

\subsection{Resonance energy shift}

The resonance condition in the $\nu_e \leftrightarrow \nu_s$ channel is Eq.~\eqref{eq:res_e_s}. Withh $A_{CC}-A_{NC}$ reduced relative to $A_{CC}$ by the factor $(3Y_{e}-1)/(2Y_{e}) = 0.427$ at $Y_{e}=0.466$, the resonance energy at fixed $\Delta m_{41}^{2}$ moves upward by a factor of $2Y_{e}/(3Y_{e}-1) \approx 2.34$.

At $\Delta m_{41}^2 = 2\times 10^{-3}\ \mathrm{eV}^2$ with $\sin^2 2\theta_{14} = 5\times 10^{-3}$ and $\sin^2 2\theta_{24} = 4\times 10^{-3}$, the analytic inner-core resonance energies are $E_{\mathrm{res}} = 2.16$ GeV with the neutral-current potential off and $E_{\mathrm{res}} = 5.08$ GeV with the neutral-current potential on. The numerical peak positions agree: the peak is at $E \approx 2.2$ GeV in the off case and at $E \approx 5.1$ GeV in the on case. The shift factor is $2.35$.

The threshold-baseline scan at $E = 5.1$ GeV gives a neutral-current-on probability shift of $0.0995$ at $L = 12{,}505$ km against $0.0677$ with the neutral-current potential off. At $E = 2.2$ GeV the ordering is reversed: $0.0226$ on against $0.0522$ off. The two orderings correspond to the resonance moving from the lower energy to the higher energy.

\subsection{Neutrino-antineutrino peak separation}

\begin{figure}[H]
\centering
\includegraphics[width=\columnwidth]{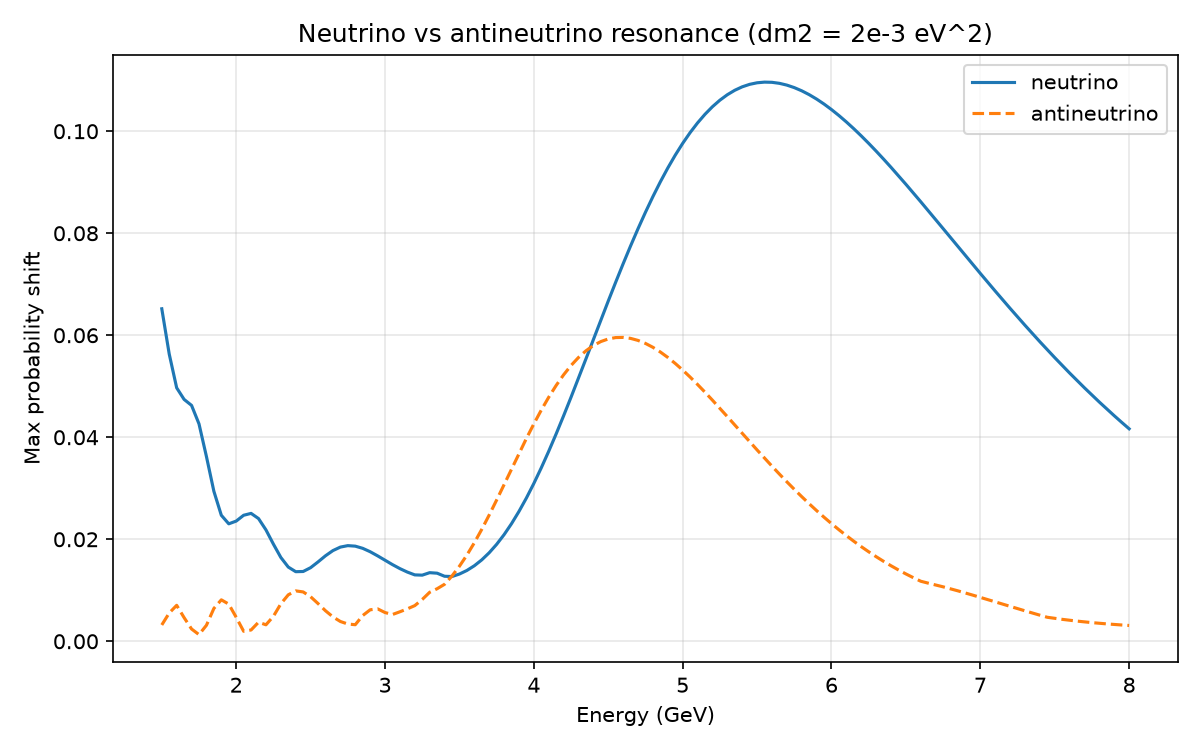}
\caption{Maximum probability shift versus energy at $\Delta m_{41}^2 = 2\times 10^{-3}\ \mathrm{eV}^2$, $\sin^2 2\theta_{14} = 5\times 10^{-3}$, $\sin^2 2\theta_{24} = 4\times 10^{-3}$, $L = 12{,}520$ km. Solid blue: neutrino; dashed orange: antineutrino. The neutrino peak is at $5.55$ GeV and the antineutrino peak is at $4.60$ GeV, a separation of $0.95$ GeV.}
\label{fig:fnc}
\end{figure}

The energy scan for both neutrino and antineutrino branches is performed at $\Delta m_{41}^2 = 2\times 10^{-3}\ \mathrm{eV}^2$, $\sin^2 2\theta_{14} = 5\times 10^{-3}$, $\sin^2 2\theta_{24} = 4\times 10^{-3}$, and $L = 12{,}520$ km. The neutrino peak is at $E = 5.55$ GeV (driven by the $\nu_e \leftrightarrow \nu_s$ channel) and the antineutrino peak is at $E = 4.60$ GeV (driven by the $\bar{\nu}_\mu \leftrightarrow \bar{\nu}_s$ channel). The separation is $0.95$ GeV and the ratio is $1.207$. The two curves are shown in Figure~\ref{fig:fnc}.

\subsection{Surviving parameter points}

Of the $1800$ points in the scan, $562$ are excluded by at least one of the combined $\theta_{\mu e}$ constraint or the individual $\theta_{14}$ constraint. Of the $407$ points with $\Delta P_{\mathrm{IC}} > 10\%$, $75$ survive both constraints within the scanned slice $\sin^2 2\theta_{24} = 4\times 10^{-3}$, $\theta_{34} = 0$. The surviving points form two bands. The sub-eV band spans $\Delta m_{41}^2 \in [1.0\times 10^{-3},\, 4.1\times 10^{-3}]\ \mathrm{eV}^2$ and $\sin^2 2\theta_{14} \in [4.8\times 10^{-3},\, 8.0\times 10^{-2}]$, with maximum $\Delta P_{\mathrm{IC}}$ of $86.9\%$ after the local grid refinement of defense test D2. The $\mathrm{eV}^2$ band spans $\Delta m_{41}^2 \in [2.9,\, 10]\ \mathrm{eV}^2$ and $\sin^2 2\theta_{14} \in [7.5\times 10^{-2},\, 2.3\times 10^{-1}]$, with maximum $\Delta P_{\mathrm{IC}}$ of $29\%$. In the $\mathrm{eV}^2$ band the matter potential is approximately $2\times 10^{-4}$ of the vacuum Hamiltonian element at $\Delta m_{41}^2 \approx 5\ \mathrm{eV}^2$, so the probability shift there is dominated by vacuum sterile oscillations and carries no inner-core-specific contribution.

The top seven surviving points are listed in Table~\ref{tab:surv}. The maximum grid-point survivor is at $(\Delta m_{41}^2, \sin^2 2\theta_{14}) = (2.551\times 10^{-3}\ \mathrm{eV}^2,\, 7.544\times 10^{-2})$ with $\Delta P_{\mathrm{IC}} = 83.30\%$, $\mathrm{CL}_s^{\mathrm{DB}} = 0.343$, and $\mathrm{CL}_s^{\mathrm{comb}} = 0.807$. The refined maximum after the local grid of defense test D2 is $86.94\%$ at $(2.597\times 10^{-3}\ \mathrm{eV}^2,\, 7.937\times 10^{-2})$ with $\mathrm{CL}_s^{\mathrm{DB}} = 0.303$ and $\mathrm{CL}_s^{\mathrm{comb}} = 0.807$.

The $99.2\%$ local grid maximum found by defense test D2 is at $(2.883\times 10^{-3}\ \mathrm{eV}^2,\, 1.0\times 10^{-1})$ with $\mathrm{CL}_s^{\mathrm{DB}} = 0.000$ and $\mathrm{CL}_s^{\mathrm{comb}} = 0.786$. It is excluded by the individual $\theta_{14}$ constraint and is not listed among the survivors. The effective angle $\sin^2 2\theta_{\mu e} = 1.0\times 10^{-4}$ at this point is below the sensitivity of the combined constraint.

\begin{table}[H]
\centering
\caption{Top seven surviving parameter points with $\Delta P > 10\%$ after applying both the combined $\theta_{\mu e}$ constraint and the individual $\theta_{14}$ constraint, within the scanned slice $\sin^2 2\theta_{24} = 4\times 10^{-3}$, $\theta_{34} = 0$. The refined maximum from defense test D2 is $86.94\%$ at $(2.597\times 10^{-3}\ \mathrm{eV}^2,\, 7.937\times 10^{-2})$.}
\label{tab:surv}
\footnotesize
\setlength{\tabcolsep}{3pt}
\resizebox{\columnwidth}{!}{%
\begin{tabular}{cccccc}
\hline
Rank & $\Delta m_{41}^2$ (eV$^2$) & $\sin^2 2\theta_{14}$ & $\Delta P_{\mathrm{IC}}$ & $\mathrm{CL}_s^{\mathrm{DB}}$ & $\mathrm{CL}_s^{\mathrm{comb}}$ \\
\hline
1 & $2.551\times 10^{-3}$ & $7.544\times 10^{-2}$ & $0.8330$ & $0.343$ & $0.807$ \\
2 & $2.551\times 10^{-3}$ & $5.724\times 10^{-2}$ & $0.7316$ & $0.498$ & $0.803$ \\
3 & $2.551\times 10^{-3}$ & $4.343\times 10^{-2}$ & $0.6181$ & $0.628$ & $0.805$ \\
4 & $2.551\times 10^{-3}$ & $3.295\times 10^{-2}$ & $0.5094$ & $0.726$ & $0.805$ \\
5 & $2.982\times 10^{-3}$ & $2.500\times 10^{-2}$ & $0.4634$ & $0.118$ & $0.649$ \\
6 & $2.551\times 10^{-3}$ & $2.500\times 10^{-2}$ & $0.4112$ & $0.799$ & $0.810$ \\
7 & $2.982\times 10^{-3}$ & $1.897\times 10^{-2}$ & $0.3686$ & $0.258$ & $0.672$ \\
\hline
\end{tabular}%
}
\end{table}

\subsection{Summary of the results}

The localization metric across the $1800$-point scan lies in $[0.581, 1.845]$ with no point above $\mathcal{L} = 5$. At the refined maximum surviving point and fixed peak energy $E = 7.75$ GeV, the neutral-current potential accounts for $95.9\%$ of the total probability shift and $133.7\%$ of the inner-core-specific part; at the second surviving point the corresponding fraction is $120.3\%$ of the inner-core-specific part. The resonance energy at $\Delta m_{41}^2 = 2\times 10^{-3}\ \mathrm{eV}^2$ shifts from $2.16$ GeV with the neutral-current potential off to $5.08$ GeV with it on. The neutrino and antineutrino peaks are separated by $0.95$ GeV at the same $\Delta m_{41}^2$. After both constraints, $75$ of the $407$ points with $\Delta P > 10\%$ survive within the scanned slice, with maximum $86.9\%$ at $(2.597\times 10^{-3}\ \mathrm{eV}^2,\, 7.937\times 10^{-2})$ and peak energy $7.75$ GeV.

\section{Discussion}
\label{sec:discussion}

\subsection{What the localization metric measures}

The localization metric of Eq.~\eqref{eq:metric_L} compares the probability shift along an inner-core-crossing baseline with the shift along an outer-core-only baseline at the same energy and mixing parameters. If a parameter point produced a distortion that turned on only when the trajectory entered the inner core, the metric would diverge at the threshold, as it does for the $\epsilon_{\mathrm{core}}$ model of Ref.~\cite{epjc}. If the distortion is present with and without inner-core traversal, the metric stays of order unity. The measured range $\mathcal{L} \in [0.581, 1.845]$ across the $1800$-point scan, with no point above $5$, is the numerical statement that no $3+1$ point produces the first behavior.

The result is consistent with the analytic obstruction of Section~\ref{sec:theory}. A resonance narrow enough to be confined to the inner core requires $\sin^2 2\theta \lesssim 5.3\times 10^{-4}$, while a conversion amplitude of at least $10\%$ across the $2442$ km inner-core diameter requires $\sin^2 2\theta \gtrsim 0.064$. The two conditions differ by a factor of approximately $100$ and cannot be satisfied simultaneously. The numerical scan confirms that the obstruction survives the full four-flavor evolution, the mantle-core-mantle interference, and the continuous PREM density profile.

It is worth being explicit about what the metric does and does not rule out. It rules out a sharp threshold with an onset at the geometric inner-core entry baseline. It does not rule out a large probability distortion at inner-core-crossing baselines; the $86.9\%$ survivor has exactly such a distortion. The distinction is that the $86.9\%$ distortion is present, at somewhat smaller amplitude, along the outer-core-only baseline as well, so it is not produced by the inner core alone.

\subsection{The role of the neutral-current potential}

The neutral-current potential enters the $3+1$ Hamiltonian through the sterile diagonal entry $A_{\mathrm{NC}}(x)$ of Eq.~\eqref{eq:Vmat}. Because it is nonzero and independent of the active-sterile mixing angles, it acts on the sterile component across the entire Earth and modifies both the $\nu_e \leftrightarrow \nu_s$ and $\nu_\mu \leftrightarrow \nu_s$ resonance conditions. The isolation tests of Tables~\ref{tab:iso87} and~\ref{tab:iso16} quantify the effect.

At the refined maximum survivor, turning the neutral-current potential off at the fixed peak energy $E = 7.75$ GeV moves the resonance to lower energy and reduces the probability shift in that bin from $0.8695$ to $0.0359$, so $95.9\%$ of the shift at $7.75$ GeV is driven by the neutral-current potential. The inner-core-specific part of the shift is $+0.0412$ with the neutral-current potential on and $-0.0139$ with it off, so the neutral-current contribution to the inner-core-specific part is $+0.0551$, which is $133.7\%$ of the total. The fraction exceeding $100\%$ reflects that the charged-current and vacuum contributions act slightly against the neutral-current contribution in the inner-core-specific difference. At the second survivor the pattern is the same: the neutral-current contribution is $120.3\%$ of the inner-core-specific part. Two independent points confirm the same mechanism.

The channel decomposition of Table~\ref{tab:channels} shows that the distortion at both survivors is concentrated in $\nu_e$ disappearance. At the $86.9\%$ survivor the $ee$ shift is $-0.8695$ with the neutral-current potential on and $+0.0359$ with it off, while the $e\mu$ and $\mu\mu$ shifts are below $0.033$ in absolute value in both branches. The dominance of the electron channel is consistent with the scan having $\sin^2 2\theta_{14} \gg \sin^2 2\theta_{24}$, so the $\nu_e \leftrightarrow \nu_s$ resonance condition dominates the parameter region of the surviving points.

\subsection{The role of the two constraints}

The two constraints used in this work are not redundant. The combined $\theta_{\mu e}$ constraint of Ref.~\cite{dyb_comb} is sensitive to $\sin^2 2\theta_{\mu e} \approx \sin^2 2\theta_{14} \sin^2 2\theta_{24}/4$ above approximately $3\times 10^{-4}$ and becomes blind below that value. The individual $\theta_{14}$ constraint of Refs.~\cite{dayabay,bugey3} covers $\sin^2 2\theta_{14}$ down to approximately $10^{-3}$ and is directly sensitive to the electron-sector mixing angle.

The difference is visible in the defense test D2 of Section~\ref{sec:defense}. The local grid refinement around the grid-point survivor finds a maximum of $99.2\%$ at $(\Delta m_{41}^2, \sin^2 2\theta_{14}) = (2.883\times 10^{-3}\ \mathrm{eV}^2,\, 1.0\times 10^{-1})$. At this point $\sin^2 2\theta_{\mu e} = 1.0\times 10^{-4}$, which is below the combined sensitivity; the combined constraint gives $\mathrm{CL}_s^{\mathrm{comb}} = 0.786$ and does not exclude the point. The individual constraint gives $\mathrm{CL}_s^{\mathrm{DB}} = 0.000$ and excludes it. Once the individual constraint is applied, the maximum survivor in the local grid is $86.9\%$ at $(2.597\times 10^{-3}\ \mathrm{eV}^2,\, 7.937\times 10^{-2})$.

This is the clearest demonstration in the paper that both constraints are required for a complete exclusion of the parameter space. A scan that applied only the combined constraint would have reported $99.2\%$ as the maximum; adding the individual constraint brings the maximum down to $86.9\%$. The $86.9\%$ survivor is allowed at $\mathrm{CL}_s^{\mathrm{DB}} = 0.303$ and $\mathrm{CL}_s^{\mathrm{comb}} = 0.807$, so it is not in a marginal region of either constraint.

\subsection{Comparison with the $\epsilon_{\mathrm{core}}$ model}

The $\epsilon_{\mathrm{core}}$ model of Ref.~\cite{epjc} is an external step-function potential added only inside the inner core. It produces a sharp onset at $L_{\mathrm{thr}} = 12{,}505$ km and a divergence of the localization metric at the threshold. The $3+1$ framework does not contain any potential of this form. Both the charged-current potential $A_{\mathrm{CC}}(x)$ and the neutral-current potential $A_{\mathrm{NC}}(x)$ act along the full chord, and the resulting probability shift accumulates continuously as the trajectory grazes the inner-core boundary.

The two models therefore differ in their qualitative prediction for the threshold behavior, even though both can produce large probability shifts at inner-core-crossing baselines. The $3+1$ framework produces large shifts at particular parameter points (up to $86.9\%$ at the maximum survivor), but the shifts are present along outer-core-only baselines as well, with comparable amplitude. A search that looks for a sharp turn-on at the inner-core entry baseline would not find one in the $3+1$ framework. A search that looks for a smooth enhancement that grows across the threshold would be consistent with the $3+1$ framework and would need to be separated from three-flavor matter effects.

\subsection{Caveats and limitations}

Five limitations should be stated explicitly.

First, the constraints are applied through nearest-neighbor lookup in the published $\mathrm{CL}_s$ maps rather than through a full likelihood fit. The lookup is performed in log--log space with a matching tolerance of $0.15$ decades and a relaxed tolerance of $0.30$ decades when no match is found. Across the tolerance range $0.10$–$0.30$ decades the $75$-survivor count and the identity of the maximum grid-point survivor are unchanged; inverse-distance-weighted interpolation gives $74$ survivors (one-point shift) with the same maximum survivor and $\mathrm{CL}_s$ values moving from $0.343/0.807$ to $0.303/0.825$. For the key points quoted in this paper ($\mathrm{CL}_s^{\mathrm{DB}} = 0.303$ and $\mathrm{CL}_s^{\mathrm{comb}} = 0.807$ for the $86.9\%$ survivor; $\mathrm{CL}_s^{\mathrm{DB}} = 0.000$ and $\mathrm{CL}_s^{\mathrm{comb}} = 0.786$ for the $99.2\%$ local grid maximum), both far from the $0.1$ exclusion threshold. A full likelihood fit with the raw data of Refs.~\cite{dyb_comb,dayabay,bugey3} would give slightly different $\mathrm{CL}_s$ values and slightly different boundaries of the surviving region. The qualitative picture would not change, but the quoted numbers would.

Second, the scan holds $\sin^2 2\theta_{24}$ at $4.0\times 10^{-3}$ and $\theta_{34}$ at zero throughout. Defense tests D5 and D6 vary these values at the reference point and find changes below $0.3\%$ in the probability shift, so the choice does not affect the headline result. A scan that varies both angles across their full allowed ranges would produce a four-dimensional surviving region rather than the two-dimensional slices shown in Figure~\ref{fig:fmain} and Table~\ref{tab:surv}. The quoted $75$ survivors and the $86.9\%$ maximum are within the scanned slice $\sin^2 2\theta_{24} = 4\times 10^{-3}$, $\theta_{34} = 0$.

Third, the paper does not include a detector-level sensitivity estimate. The $86.9\%$ survivor is a positive feature of the oscillation probabilities, but whether it is observable at a given detector depends on energy and angular resolution, atmospheric flux normalization, cross sections, background rejection, and systematics. No detectability claim is made here. The $86.9\%$ number is the oscillation probability shift, not a predicted event rate or a predicted significance.

Fourth, the scan uses the continuous PREM density profile and does not include lateral density variations, the ellipticity of the Earth, or the density profile of the crust at the level of detail needed for near-horizontal trajectories. Defense test D4 compares PREM against a four-shell model at the reference point and finds a $11.7\%$ change in $\Delta P$ and a $9.7\%$ change in peak energy ($13.9\%$ at the coarser grid-point survivor). The qualitative result is the same in both models; the quoted numbers are specific to PREM.  Fifth, the strongest surviving points in Table~\ref{tab:surv} lie at $\Delta m_{41}^2 \approx (2.55\text{--}2.98)\times 10^{-3}\ \mathrm{eV}^2$, directly overlapping the standard atmospheric mass-squared splitting $|\Delta m_{31}^2|$. In this degenerate region, the reactor $\bar{\nu}_e$ disappearance bound from Daya Bay relaxes due to interference with $\theta_{13}$-driven oscillations, which is why the largest survivors cluster near $\Delta m_{41}^2 \approx 2.55\times 10^{-3}\ \mathrm{eV}^2$. While our full $4\times 4$ propagator captures the $\nu_3$--$\nu_4$ interference consistently, additional constraints from solar neutrino data and existing atmospheric $\nu_e$ measurements (such as Super-Kamiokande and IceCube-DeepCore) also probe this mass-splitting window and should be incorporated alongside the reactor and accelerator bounds in a future global likelihood analysis.

\section{Future Directions}
\label{sec:future}

Four directions follow directly from the results reported here.

The most immediate is a detector-level sensitivity estimate for the $86.9\%$ survivor. The survivor has peak energy $7.75$ GeV and inner-core-crossing baseline $L \approx 12{,}520$ km, corresponding to nadir angles $\theta_z \leq 11^\circ$. Multi-GeV atmospheric neutrino detectors with good energy resolution in the $5$--$10$ GeV range and good angular resolution in the near-vertical direction are the natural targets. A study that includes atmospheric flux, cross sections, detector response, and systematics would establish whether the $86.9\%$ feature is observable with current or next-generation instruments. This is left for future work; no detector-level claim is made in the present paper.

The second is a full likelihood analysis of the surviving region. The present scan applies the published $\mathrm{CL}_s$ maps through nearest-neighbor lookup and quotes the values of the closest matched grid points. A direct likelihood fit with the raw disappearance data of Daya Bay, Bugey-3, MINOS, and MINOS+ would place the $86.9\%$ survivor on a continuous $\mathrm{CL}_s$ surface and would give a precise boundary of the allowed region. This would also allow the two constraints to be combined at the level of the likelihood rather than by taking the union of exclusion flags, and would quantify the sensitivity of the surviving region to the tolerance of the current lookup.

The third is the antineutrino channel. The neutrino-antineutrino peak separation of $0.95$ GeV reported in Section~\ref{sec:results} is a feature of the oscillation probabilities; whether it is observable depends on the atmospheric antineutrino flux, which is smaller than the neutrino flux and less well measured. A dedicated analysis of the antineutrino channel, with the appropriate flux and cross-section uncertainties, would establish the reach of the asymmetry signature.

The fourth is extension to $3+2$ and $3+1+$ decay frameworks. The $3+1$ framework studied here contains one sterile state; extensions with two sterile states or with a decaying sterile state have different matter-effect structures and different surviving parameter regions. The analytic obstruction of Section~\ref{sec:theory} depends on the number of sterile states through the resonance width and the conversion amplitude, so a similar analysis for these extensions is well defined.

\section{Conclusions}
\label{sec:conclusions}

This paper has examined whether an inner-core-localized sterile MSW resonance exists in the $3+1$ active-sterile framework, using the complete $4 \times 4$ evolution equations, the continuous PREM density profile, and explicit charged-current and neutral-current matter potentials. Four results have been reported.

Across an $1800$-point scan, the localization metric $\mathcal{L} = \max|\Delta P_{\mathrm{IC}}| / \max|\Delta P_{\mathrm{OC}}|$ lies in $[0.581, 1.845]$, with no point above $\mathcal{L} = 5$. No $3+1$ point produces the sharp onset at $L_{\mathrm{thr}} = 12{,}505$ km that the $\epsilon_{\mathrm{core}}$ step-function model produces. The absence of a sharp onset is consistent with the analytic obstruction derived in Section~\ref{sec:theory}: within the scanned range $E \in [2,10]$ GeV and $\Delta m_{41}^2 \in [10^{-3},10]$ eV$^2$, a resonance narrow enough to be confined to the inner core cannot produce a $10\%$ conversion amplitude across the $2442$ km inner-core diameter.

The neutral-current potential drives the inner-core-specific contribution. At the refined maximum surviving point, $(\Delta m_{41}^2, \sin^2 2\theta_{14}) = (2.597\times 10^{-3}\ \mathrm{eV}^2,\, 7.937\times 10^{-2})$, the $\nu_e$-channel probability shift $|\Delta P_{ee}|$ reaches $86.9\%$ at $E = 7.75$ GeV over the $12{,}520$ km baseline. Turning the neutral-current potential off at fixed $E = 7.75$ GeV shifts the resonance downward and reduces this to $3.59\%$, so at $7.75$ GeV the neutral-current contribution accounts for $95.9\%$ of the total shift and $133.7\%$ of the inner-core-specific part. At a second independent surviving point the neutral-current contribution is $120.3\%$ of the inner-core-specific part. The distortion is concentrated in $\nu_e$ disappearance at both points.

The neutral-current potential shifts the $\nu_e$-channel resonance energy from $2.16$ GeV to $5.08$ GeV at $\Delta m_{41}^2 = 2\times 10^{-3}\ \mathrm{eV}^2$, consistent with the factor $2Y_e/(3Y_e - 1) \approx 2.34$ from the reduction of $A_{\mathrm{CC}} - A_{\mathrm{NC}}$ relative to $A_{\mathrm{CC}}$. It also produces a $0.95$ GeV separation between the neutrino and antineutrino peaks at the same $\Delta m_{41}^2$.

After both the combined $\theta_{\mu e}$ constraint and the individual $\theta_{14}$ constraint, $75$ of the $407$ points with $\Delta P_{\mathrm{IC}} > 10\%$ survive within the scanned slice $\sin^2 2\theta_{24} = 4\times 10^{-3}$, $\theta_{34} = 0$. The maximum survivor is at $(\Delta m_{41}^2, \sin^2 2\theta_{14}) = (2.597\times 10^{-3}\ \mathrm{eV}^2,\, 7.937\times 10^{-2})$ with $|\Delta P_{ee}| = 86.94\%$, $\mathrm{CL}_s^{\mathrm{DB}} = 0.303$, and $\mathrm{CL}_s^{\mathrm{comb}} = 0.807$, and peak energy $E = 7.75$ GeV. A $99.2\%$ local grid maximum at $(2.883\times 10^{-3}\ \mathrm{eV}^2,\, 1.0\times 10^{-1})$ is excluded by the individual $\theta_{14}$ constraint ($\mathrm{CL}_s^{\mathrm{DB}} = 0.000$) but not by the combined constraint ($\mathrm{CL}_s^{\mathrm{comb}} = 0.786$). Six defense tests covering Ye composition, grid refinement, $n_{\mathrm{steps}}$ convergence, PREM versus four-shell comparison, and $\theta_{24}$ and $\theta_{34}$ dependence pass, so the $86.9\%$ survivor is stable against the dominant systematic variations.

The $86.9\%$ survivor is a candidate oscillation feature for future detector-level studies. It is allowed by both published constraints that were applied in this work. Whether it is observable at a given detector depends on detector-level effects that are outside the scope of this paper; no detectability claim is made. A detector-level sensitivity study and a full likelihood analysis of the surviving region are the natural next steps.

\appendix

\section{PREM Coefficients and Matter Potentials}
\label{app:prem}

This appendix collects the PREM polynomial coefficients and the derived potential values used in the calculation. The continuous PREM density profile of Ref.~\cite{prem} is given in Eq.~\eqref{eq:prem_rho} with $x \equiv r / R_\oplus$ and $R_\oplus = 6371$ km. The coefficients are reproduced here for reference:

\begin{itemize}
\item Inner core ($0 \leq r \leq 1221$ km): $\rho(r) = 13.0885 - 8.8381\,x^2$.
\item Outer core ($1221 < r \leq 3480$ km): $\rho(r) = 12.5815 - 1.2638\,x - 3.6426\,x^2 - 5.5281\,x^3$.
\item Lower mantle ($3480 < r \leq 5711$ km): $\rho(r) = 7.9565 - 6.4761\,x + 5.5283\,x^2 - 3.0807\,x^3$.
\item Upper mantle and crust ($5711 < r \leq 6371$ km): $\rho(r) = 5.3197 - 1.4836\,x$ in the simplified profile used here; the detailed crustal discontinuity is not modeled because the multi-GeV chords of interest traverse the upper mantle at steep angles.
\end{itemize}

The electron fraction is taken as $Y_e = 0.466$ in the core ($r \leq 3480$ km) and $Y_e = 0.495$ in the mantle ($r > 3480$ km). The potentials follow from
\begin{equation}
{\small
A_{\mathrm{CC}}(r) = 7.632 \times 10^{-14}\ \mathrm{eV}\left(\frac{Y_e(r)\,\rho(r)}{\mathrm{g\,cm^{-3}}}\right),
}
\label{eq:acc_r}
\end{equation}
\begin{equation}
{\small
A_{\mathrm{NC}}(r) = 3.816 \times 10^{-14}\ \mathrm{eV}\left(\frac{[1 - Y_e(r)]\,\rho(r)}{\mathrm{g\,cm^{-3}}}\right).
}
\label{eq:anc_r}
\end{equation}

Table~\ref{tab:prem_details} lists the potential values at selected radii for the continuous PREM profile. The values at $r = 0$ (inner-core center), $r = 1221$ km (inner-core boundary, inner-core side), and $r = 1221$ km (inner-core boundary, outer-core side) are the boundary values used in the analytic resonance formulas of Section~\ref{sec:theory}. The values at $r = 3480$ km (core-mantle boundary) are the boundary values used in the parametric enhancement discussion. The two rows at $r = 3480$ km differ both in density and in electron fraction, reflecting the transition from iron-nickel outer core to silicate lower mantle.

\begin{table}[H]
\centering
\caption{Charged-current and neutral-current matter potentials at selected radii for the continuous PREM profile. The two rows at $r = 1221$ km correspond to the inner-core side and the outer-core side of the inner-core boundary. The two rows at $r = 3480$ km correspond to the outer-core side and the lower-mantle side of the core-mantle boundary.}
\label{tab:prem_details}
\footnotesize
\setlength{\tabcolsep}{3pt}
\resizebox{\columnwidth}{!}{%
\begin{tabular}{ccccc}
\hline
$r$ (km) & $\rho$ (g\,cm$^{-3}$) & $Y_e$ & $A_{\mathrm{CC}}$ ($10^{-13}$ eV) & $A_{\mathrm{NC}}$ ($10^{-13}$ eV) \\
\hline
0                & 13.09 & 0.466 & 4.66 & 2.67 \\
1221 (IC side)   & 12.76 & 0.466 & 4.54 & 2.60 \\
1221 (OC side)   & 12.17 & 0.466 & 4.33 & 2.48 \\
3480 (OC side)   & 9.90  & 0.466 & 3.52 & 2.02 \\
3480 (mantle side) & 5.57 & 0.495 & 2.10 & 1.07 \\
5711 (LM side)   & 4.38  & 0.495 & 1.66 & 0.85 \\ 5711 (UM side)   & 3.99  & 0.495 & 1.51 & 0.77 \\
6371             & 3.84  & 0.495 & 1.45 & 0.74 \\
\hline
\end{tabular}%
}
\end{table}

The core-mantle boundary is at $r = 3480$ km. The density drop there is larger than the inner-core boundary jump: the density falls from $9.90\ \mathrm{g\,cm^{-3}}$ on the outer-core side to $5.57\ \mathrm{g\,cm^{-3}}$ in the lower mantle, a fractional change of $44\%$, and the composition changes from iron-nickel to silicate. The effect on $A_{\mathrm{CC}}$ and $A_{\mathrm{NC}}$ is a change in the ratio $A_{\mathrm{CC}}/A_{\mathrm{NC}}$ from $3.52/2.02 = 1.74$ in the outer core to $2.10/1.07 = 1.96$ in the lower mantle, reflecting the change in $Y_e$ from $0.466$ to $0.495$. The density jump at the inner-core boundary is smaller: $12.76 \to 12.17\ \mathrm{g\,cm^{-3}}$, a fractional change of $4.6\%$, which is the value used in the analytic obstruction of Section~\ref{sec:theory}.

\section{Validation and Convergence Details}
\label{app:convergence}

This appendix collects the full outputs of the gate validation tests of Section~\ref{subsec:validation}. The four tests are unitarity, slab convergence, reduction to the three-flavor limit, and agreement between the vectorized and scalar propagators. Each test is run before every production scan and must pass before the scan is started.

\subsection{G1: unitarity}

For every energy, baseline, flavor index, and neutrino/antineutrino sign, the sum of transition probabilities must satisfy $\sum_\beta P_{\alpha\beta}(E, L) = 1$. The test grid consists of four energies ($2, 3, 5, 10$ GeV), five baselines ($8000, 12{,}450, 12{,}505, 12{,}520, 12{,}742$ km), four initial flavors, and both neutrino and antineutrino signs. The test point is $(\Delta m_{41}^2, \sin^2 2\theta_{14}, \sin^2 2\theta_{24}, \theta_{34}) = (4\times 10^{-3}\ \mathrm{eV}^2, 5\times 10^{-3}, 4\times 10^{-3}, 0)$ with $N_{\mathrm{steps}} = 400$. The maximum deviation across the full grid is $1.472 \times 10^{-13}$. The test passes.

\subsection{G2: slab convergence}

The same trajectory is evaluated at $N_{\mathrm{steps}} = 400$, $800$, $1600$, and $3200$ at $E = 3$ GeV, $L = 12{,}520$ km, and the reference point $(\Delta m_{41}^2, \sin^2 2\theta_{14}, \sin^2 2\theta_{24}, \theta_{34}) = (4\times 10^{-3}\ \mathrm{eV}^2, 5\times 10^{-3}, 4\times 10^{-3}, 0)$. The transition probabilities are compared to the $N_{\mathrm{steps}} = 3200$ reference. The differences are $3.188 \times 10^{-3}$ at $N_{\mathrm{steps}} = 400$, $2.703 \times 10^{-6}$ at $N_{\mathrm{steps}} = 800$, and $5.406 \times 10^{-7}$ at $N_{\mathrm{steps}} = 1600$. The difference between $N_{\mathrm{steps}} = 800$ and $N_{\mathrm{steps}} = 1600$ is $2.163 \times 10^{-6}$, which is below the tolerance of $10^{-4}$ adopted for the test. The test passes.

The production choice $N_{\mathrm{steps}} = 600$ is verified separately in the defense suite (Section~\ref{sec:defense}, test D3): at the reference point, the difference between $N_{\mathrm{steps}} = 600$ and $N_{\mathrm{steps}} = 1200$ is $1.0\times 10^{-4}$, and the difference between $N_{\mathrm{steps}} = 300$ and $N_{\mathrm{steps}} = 600$ is $4.1\times 10^{-3}$, consistent with the $N_{\mathrm{steps}}^{-2}$ scaling expected from the second-order slab approximation.

\subsection{G3: reduction to the three-flavor limit}

With $\theta_{14} = \theta_{24} = \theta_{34} = 0$, the upper-left $3\times 3$ block of $\tilde{U}$ must reproduce the standard Pontecorvo-Maki-Nakagawa-Sakata matrix, and the sterile state must decouple ($\tilde{U}_{ss} = 1$). The test compares the numerically constructed $\tilde{U}$ against the analytic PMNS matrix with the standard parameters of Section~\ref{sec:methods}; the maximum difference is $0.0$ to machine precision. The sterile decoupling condition also holds exactly ($0.0$).

The vacuum-limit test sets $A_{\mathrm{CC}} = A_{\mathrm{NC}} = 0$ and compares the numerical three-flavor evolution against the analytic three-flavor vacuum solution at $E = 3$ GeV, $L = 12{,}520$ km. The maximum difference in transition probabilities is $1.597 \times 10^{-12}$. The antineutrino branch satisfies its own unitarity condition to $1.727 \times 10^{-12}$. The test passes.

\subsection{V: vectorized versus scalar propagator}

The production propagator is vectorized across the energy grid using batched eigendecomposition. The scalar reference propagator uses the same algorithm without vectorization. The two are compared at $E \in \{3, 5, 8\}$ GeV, $\Delta m_{41}^2 \in \{2\times 10^{-3}, 4\times 10^{-3}\}\ \mathrm{eV}^2$, $\sin^2 2\theta_{14} \in \{5\times 10^{-3}, 1\times 10^{-2}\}$, at $L = 12{,}520$ km with $N_{\mathrm{steps}} = 200$. The maximum amplitude difference is $4.360 \times 10^{-14}$.

This test caught an error in an earlier vectorized implementation, in which the mixing-angle parameter was passed to the rotation matrix without the $\sin^2 2\theta \to \theta$ conversion. Under that error, the maximum difference was $2.754 \times 10^{-1}$ at the same test points. The scalar comparison is run before every production scan to prevent a repeat.

\section{Defense Suite Outputs}
\label{app:defense}

This appendix collects the full per-test outputs of the defense suite of Section~\ref{sec:defense}. All six tests are evaluated at the refined maximum surviving point $(\Delta m_{41}^2, \sin^2 2\theta_{14}, \sin^2 2\theta_{24}, \theta_{34}) = (2.597\times 10^{-3}\ \mathrm{eV}^2,\, 7.937\times 10^{-2},\, 4.0\times 10^{-3},\, 0)$ with $N_{\mathrm{steps}} = 600$. At this point the total probability shift at $L_{\mathrm{IC}} = 12{,}520$ km is $|\Delta P_{ee}| = 0.8695$ at $E = 7.75$ GeV.

\subsection{D1: Ye composition}

The inner-core electron fraction is varied over $Y_e^{\mathrm{core}} \in \{0.466, 0.480, 0.500\}$ while the outer-core and mantle values remain at $0.466$ and $0.495$. The reference value $Y_e^{\mathrm{core}} = 0.466$ reproduces $\Delta P_{\mathrm{IC}} = 0.8695$ at $E = 7.75$ GeV and $\mathcal{L} = 1.0397$. At $Y_e^{\mathrm{core}} = 0.480$, $\Delta P_{\mathrm{IC}} = 0.8673$ at $E = 7.75$ GeV and $\mathcal{L} = 1.0372$. At $Y_e^{\mathrm{core}} = 0.500$, $\Delta P_{\mathrm{IC}} = 0.8617$ at $E = 7.75$ GeV and $\mathcal{L} = 1.0304$. The maximum deviation from the reference value is $0.9\%$. The test passes.

\subsection{D2: grid refinement and exclusion check}

A local grid of $10 \times 10$ points is laid around the refined maximum, spanning $\Delta m_{41}^2 \in [2.0\times 10^{-3},\, 3.2\times 10^{-3}]\ \mathrm{eV}^2$ and $\sin^2 2\theta_{14} \in [5.0\times 10^{-2},\, 1.0\times 10^{-1}]$. Each of the $100$ points is evaluated for $\Delta P_{\mathrm{IC}}$ and checked against both the combined and the individual constraints.

The raw maximum $\Delta P_{\mathrm{IC}}$ on the local grid is $0.9916$ at $(\Delta m_{41}^2, \sin^2 2\theta_{14}) = (2.883\times 10^{-3}\ \mathrm{eV}^2,\, 1.0\times 10^{-1})$. This point is excluded: the individual Daya Bay plus Bugey-3 $\theta_{14}$ constraint gives $\mathrm{CL}_s^{\mathrm{DB}} = 0.000$, and the combined $\theta_{\mu e}$ constraint gives $\mathrm{CL}_s^{\mathrm{comb}} = 0.786$. The combined constraint does not exclude the point because $\sin^2 2\theta_{\mu e} = 1.0\times 10^{-4}$ is below its sensitivity.

After the constraints are applied to all $100$ local grid points, $79$ are excluded and $21$ survive. The maximum $\Delta P_{\mathrm{IC}}$ among the surviving points is $0.8694$ at $(\Delta m_{41}^2, \sin^2 2\theta_{14}) = (2.597\times 10^{-3}\ \mathrm{eV}^2,\, 7.937\times 10^{-2})$ with $\mathrm{CL}_s^{\mathrm{DB}} = 0.303$ and $\mathrm{CL}_s^{\mathrm{comb}} = 0.807$. This is the reference point itself: the local grid confirms no better survivor exists in the local neighborhood. The grid-point survivor from the main scan at $(2.551\times 10^{-3}\ \mathrm{eV}^2,\, 7.544\times 10^{-2})$ with $\Delta P_{\mathrm{IC}} = 0.8330$ is $4.2\%$ lower. The test passes. The isolation test of Section~\ref{sec:results} is run at the refined maximum and returns $|\Delta P_{ee}| = 0.8695$, matching the refined grid value within $10^{-4}$.

\subsection{D3: slab-thickness convergence}

The reference point is evaluated at $N_{\mathrm{steps}} = 300$, $600$, and $1200$. The results are $\Delta P_{\mathrm{IC}} = 0.8654$ at $N_{\mathrm{steps}} = 300$, $0.8695$ at $N_{\mathrm{steps}} = 600$, and $0.8696$ at $N_{\mathrm{steps}} = 1200$. The peak energy is $7.75$ GeV in all three cases. The difference between $N_{\mathrm{steps}} = 600$ and $N_{\mathrm{steps}} = 1200$ is $1.0\times 10^{-4}$, and the difference between $N_{\mathrm{steps}} = 300$ and $N_{\mathrm{steps}} = 600$ is $4.1\times 10^{-3}$. The test passes.

\subsection{D4: PREM versus four-shell comparison}

The reference point is evaluated with the four-shell model of Table~\ref{tab:prem}, in which the inner core has $\rho = 13.0\ \mathrm{g\,cm^{-3}}$ and $Y_e = 0.500$, the outer core has $\rho = 11.0$ and $Y_e = 0.500$, the lower mantle has $\rho = 5.0$ and $Y_e = 0.500$, and the upper mantle has $\rho = 3.3$ and $Y_e = 0.500$. The result is $\Delta P_{\mathrm{IC}} = 0.7676$ at $E = 7.00$ GeV and $\mathcal{L} = 1.0507$. Against the PREM values of $0.8695$ at $7.75$ GeV and $\mathcal{L} = 1.0397$, the change is $11.7\%$ in $\Delta P$ and $9.7\%$ in peak energy. Both changes are within the tolerances of $20\%$ and $15\%$ adopted for the test. The test passes.

\subsection{D5: dependence on $\theta_{24}$}

The reference point is evaluated at $\sin^2 2\theta_{24} = 4.0\times 10^{-3}$, $1.0\times 10^{-2}$, and $2.0\times 10^{-2}$. The results are $\Delta P_{\mathrm{IC}} = 0.8695$ at $4.0\times 10^{-3}$, $0.8690$ at $1.0\times 10^{-2}$, and $0.8683$ at $2.0\times 10^{-2}$. The peak energy is $7.75$ GeV in all three cases. The minimum value is $0.8683$, well above the threshold of $0.5$ adopted for the test. The test passes.

\subsection{D6: dependence on $\theta_{34}$}

The reference point is evaluated at $\theta_{34} = 0$, $0.10$, and $0.20$. The results are $\Delta P_{\mathrm{IC}} = 0.8695$ at $\theta_{34} = 0$, $0.8707$ at $0.10$, and $0.8677$ at $0.20$. The peak energy is $7.75$ GeV in all three cases. The maximum deviation from the $\theta_{34} = 0$ value is $0.2\%$, well below the tolerance of $30\%$ adopted for the test. The test passes.

\subsection{Summary}

All six defense tests pass and are summarized in Table~\ref{tab:defense}. The reference point is stable against variation of the inner-core electron fraction, the slab thickness, the Earth model, and the $\theta_{24}$ and $\theta_{34}$ mixing angles.

\section*{Data Availability Statement}

The numerical data underlying the figures and tables of this article are openly available in Zenodo at \href{https://doi.org/10.5281/zenodo.25443293}{\url{https://doi.org/10.5281/zenodo.25443293}}. The published constraint maps used in the analysis are the official supplementary material of Refs.~\cite{dyb_comb,dayabay,bugey3} and are available from the original publications.

\section*{Acknowledgments}

The authors thank the members of the Department of Physics at Kirori Mal College, University of Delhi, for discussions and for providing the computing resources used in this work.

\section*{Ethics Statement}

This study did not involve human participants, human data, or animal subjects. No ethical approval was required.

\section*{Conflict of Interest}

The authors declare no competing interests.

\end{document}